\documentclass[prb,twocolumn,superscriptaddress,amsmath,amssymb,floatfix]{revtex4-2}
\usepackage[T1]{fontenc}
\usepackage[utf8]{inputenc}
\DeclareUnicodeCharacter{0131}{\'\i}
\DeclareUnicodeCharacter{0301}{}
\usepackage{graphicx}
\usepackage{bm}
\usepackage{xcolor}
\definecolor{linkblue}{RGB}{0,90,230}
\usepackage[colorlinks,allcolors=linkblue]{hyperref}

\newcommand{\SU}{\mathrm{SU}(2)}
\newcommand{\meV}{\,\mathrm{meV}}
\newcommand{\Stot}{S_{\text{tot}}}
\newcommand{\Ttot}{T_{\text{tot}}}

\begin{document}

\title{Triangulene dimers and trimers: meV-accurate spin gaps and exchange mechanism}

\author{Roman Rausch}

\date{\today}

\begin{abstract}
The exchange interaction between covalently coupled triangulenes is of the order of 10 meV, a tiny fraction of the electronic energy scale, and many-body calculations have so far relied on reduced models or small active spaces whose error on such gaps is unknown. 

Here I present converged ground-state energies and spin gaps of the triangulene dimer (44 sites) and trimer (66 sites) in the full Hubbard model, using the density-matrix renormalization group (DMRG). Exploiting both spin and charge SU(2) symmetry of the bipartite lattice gives effective bond dimensions about 8 times larger than with U(1) symmetries alone, and the extrapolated gaps are accurate to within 0.1 meV for the dimer and about 1 meV for the trimer (for the dimer, one can additionally exploit its Z2 mirror symmetry, which gives a further small gain). In comparison, complete active space (CAS) calculations with small active spaces miss the total energies by about 2--3 eV and the gaps by 10--25\%.

Comparison with the lowest measured excitations determines the Hubbard interaction $U$ in units of the nearest-neighbor hopping $t$, whereby a single value, $U\approx t$, reproduces them for both the dimer and the trimer. For the dimer, it yields the exchange $J=24.7$ meV and the relative biquadratic coupling $\beta=0.13$ of the bilinear-biquadratic spin model.

The exchange mechanism combines a kinetic exchange through third-neighbor hopping with a Coulomb-driven superexchange through the linking bond. At $U=t$, the kinetic exchange is found to account for 82\% of the singlet--triplet gap of the dimer, and the Coulomb-driven superexchange for 18\%. The two would be equally strong at $U=2t$.
\end{abstract}

\maketitle

\section{Introduction}

\begin{figure*}[t]
\includegraphics[width=\textwidth]{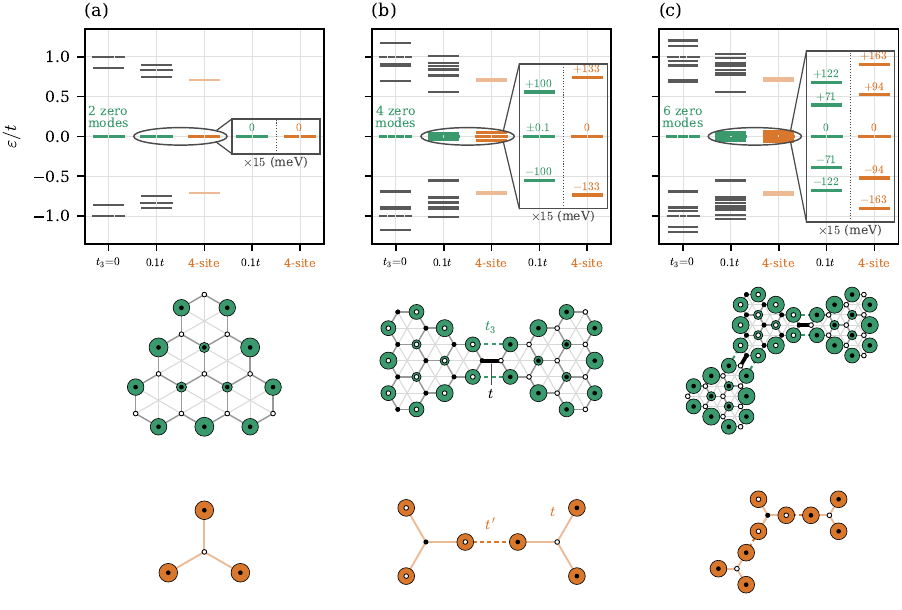}
\caption{\label{fig:levels}
Single-particle levels ($U=0$) of (a) the monomer, (b) the dimer and (c) the trimer. 
Top row plots: full model with $t_3=0$ and $t_3=0.1t$ (grey, zero-energy modes green), and the four-site model (orange). 
The circled levels near zero energy of both models are shown magnified, with their energies in meV. 
Middle row: weight of the zero-energy modes of the full model on the lattice at $t_3=0$ (disc area), which sits on the majority sublattice of each unit and vanishes on the link atoms. Small dots: global sublattices $A$ (black) and $B$ (white). Note that neighboring triangulenes have opposite majority sublattices. 
Light grey: $t_3$ within a triangulene; dashed green: $t_3$ between triangulenes, the only hopping that couples their zero-energy modes. 
Bottom row: Geometry of the four-site model. The outer sites form its majority sublattice and carry its zero-energy modes, so $t'$ couples the zero-energy modes directly.
}
\end{figure*}

\begin{figure*}[t]
\includegraphics[width=\textwidth]{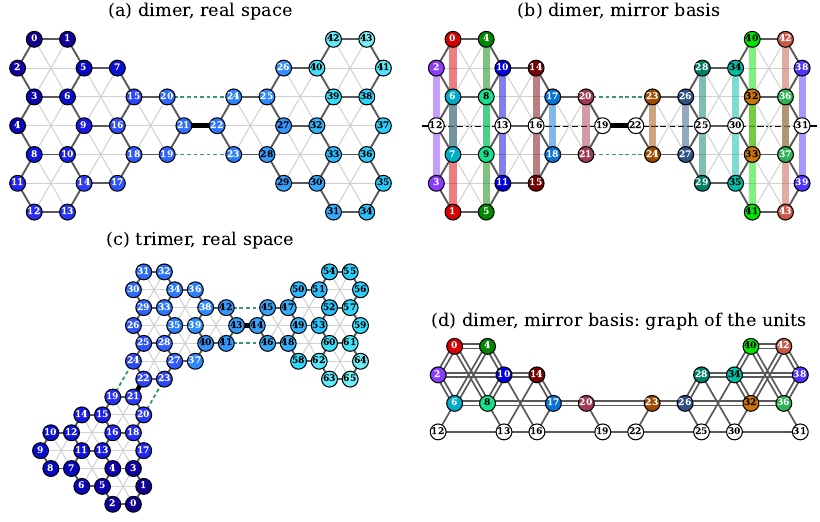}
\caption{\label{fig:structures}
Site orders used in the calculations. In (a,c) the disc colour also runs along the MPS to guide the eye. 
Dark lines: nearest-neighbour hopping $t$; thick black: linking bond; light grey: third-neighbour hopping $t_3$ inside the units; dashed green: $t_3$ between the units. 
(a) Dimer and (c) trimer in real space: certified cutwidth-optimal orders of the $t$ graph. 
(b) Dimer in the mirror basis. Each mirror pair gives an even and an odd orbital on consecutive MPS sites $i$, $i+1$; the 8 sites on the axis (white) stay single sites. 
(d) Graph that is used to find a good enumeration in the mirror basis: Each pair becomes one node, collapsed with its partner and numbered by its first MPS site. Two nodes are joined if a $t+t_3$ hopping term in the orbital basis connects them; $t$ and $t_3$ now contribute equally.}
\end{figure*}

Triangulene (or [3]triangulene after the number of hexagons along its edge) is a carbon nanoflake with 22 atoms, first predicted by Clar~\cite{Clar1953} in 1953, and synthesized in 2017~\cite{Pavlicek2017}.
Geometrically, it has two sublattices $A$ and $B$ with an imbalance $N_A-N_B=2$ (see Fig.~\ref{fig:structures}). On the one-particle level, it can be shown that it has two zero-energy modes that have support on the majority sublattice $A$ only~\cite{LonguetHiggins1950,Sutherland1986} (cf. Fig.~\ref{fig:levels} (a)). When Hubbard-type interaction $U>0$ is switched on, the Ovchinnikov--Lieb rule $\Stot=\big| N_A-N_B \big|/2=1$ predicts a triplet ground state for any $U$~\cite{Ovchinnikov1978,Lieb1989}.

Graphene nanoislands with a sublattice imbalance were predicted to carry a magnetic moment some time ago~\cite{FernandezRossier2007,Yazyev2010}, and on-surface synthesis has since made it possible to couple several triangulenes covalently and to study the resulting
collective magnetism~\cite{Mishra2020,Mishra2021}. The simplest motifs are dimers and trimers (cf. Fig.~\ref{fig:levels}), others involve nanostars~\cite{Hieulle2021} and ferromagnetically rather than antiferromagnetically coupled molecules~\cite{Cheng2022,Turco2024}.

Triangulenes are naturally coupled through their protruding minority sites via the primary hopping $t=t_1$ (see Fig.~\ref{fig:structures}). The global molecule stays bipartite, but the sublattice assignment in every second molecule flips (cf. Fig.~\ref{fig:levels}). The zero-energy modes that dwell on sublattice $A$ on one molecule dwell on sublattice $B$ on the neighboring molecule. Since the next-nearest-neighbor hopping $t_2$ only connects sites of the same sublattice, it cannot couple the zero-energy modes across the link.
Hopping between the modes is only achieved by the third-neighbor hopping $t_3$ (cf. Fig.~\ref{fig:structures}). 
Within a single triangulene, $t_2$ cannot couple the zero-energy modes either: they can be chosen as eigenstates of the $C_3$ rotation with different eigenvalues, so no $C_3$-symmetric operator (which is the pattern $t_2$ forms for a single molecule) couples them, and they are only rigidly shifted to first order.
Overall, this means that $t_3$ affects the physics more sensitively than the next-nearest neighbor hopping $t_2$, which is usually neglected.

\paragraph*{Dimers.} A triangulene dimer (cf. Fig.~\ref{fig:levels} (b)) has a spin-0 ground state by the Ovchinnikov--Lieb rule, the imbalance being $N_A-N_B=12-10 + 10-12=0$ because of the sublattice flip. On the model side, the dimer has four zero-energy modes at $t_3=0$. When $t_3$ is switched on, two shift away, while the other two are not coupled to first order and stay nearly at zero energy.
On the experimental side, the dimer has a singlet ground state with the lowest (singlet--triplet) excitation at $14\meV$~\cite{Mishra2020}. The quintet $\Stot=2$ is not visible in tunnelling spectroscopy, since a tunnelling electron changes the total spin by at most one~\cite{FernandezRossier2009}.

\paragraph*{Trimers.} A triangulene trimer has again a spin-1 ground state by the Ovchinnikov--Lieb rule, the imbalance now being $N_A-N_B=12-10 + 10-12 + 12-10=2$. On the model side, it has six zero-energy modes at $t_3=0$, out of which two remain exactly at zero when $t_3$ is switched on. On the experimental side, the trimer is consistent with an $\Stot=1$ ground state (Kondo resonance) with excitations at $11\meV$ and $35\meV$~\cite{Mishra2021}, which a CAS(6,6) calculation of the full model with $t_3=0.35\,$eV attributes to the transitions $\Stot=1\to0$ and $\Stot=1\to2$, respectively~\cite{Mishra2021}.

\paragraph*{Chains.} Experimentally, open chains with up to $N=20$ unit cells and cyclic chains with up to $N=47$ unit cells show length-dependent spin excitations and, for open chains with $N\geq9$, evidence for $S=1/2$ edge states, the hallmark of the Haldane phase~\cite{Mishra2021,Haldane1983,Affleck1987}.
On the theory side, these spectra were described by the bilinear-biquadratic (BLBQ) model
\begin{equation}
 H=J\sum_i\left[\mathbf{S}_i\cdot\mathbf{S}_{i+1}+\beta(\mathbf{S}_i\cdot\mathbf{S}_{i+1})^2\right],
\end{equation}
where $\mathbf{S}_i$ is the spin-1 operator of triangulene $i$, with $J=18\meV$ and $\beta=0.09$. These values were not fitted to the spectra, but obtained by matching the BLBQ gaps of the dimer to a geometrically simplified Hubbard model (Fig.~\ref{fig:levels}, bottom) solved with DMRG. Its $U$ was in turn set such that the model reproduces the measurements. Complete active space (CAS) calculations of the full model were used to estimate $U$ for chains with $N\le4$~\cite{Mishra2021}, using $t_3=0.35\,$eV and $U=1.9t_1$.

\paragraph*{Haldane physics.} This geometrically simplified model contains molecules of 4 rather than 22 Hubbard sites and is interesting in itself. Its Haldane phase was shown to persist in the whole $t'$-$U$ plane (where $t'$ is the intermolecular hopping) and thus does not rely on spin-1 units~\cite{Abdelwahab2025}.
The reason is that its band structure is topological, with winding number $w=1$, so that already a weak interaction leads to the Haldane phase. The same holds for the full triangulene chain, whose band structure is topological ($w=1$) for any $t_3>0$ (which shows again that $t_3$ is more relevant to the physics than $t_2$).

In all these systems, experiment and theory agree that each triangulene carries a spin-1 and that neighboring spins are coupled by an antiferromagnetic exchange $J$ of the order of $10\meV$. On the theory side, it emerges from a Hubbard model with parameters on the scale of eV. Two contributions to the exchange have been identified, and what remains open is their relative weight.

\paragraph*{Kinetic exchange.} Perturbation theory up to fourth order in the effective hopping $\tau\propto t_3$ between the zero-energy modes of neighboring molecules, with their effective on-site repulsion $\mathcal{U}\propto U$, yields for an open chain of $N$ molecules~\cite{Henriques2023}
\begin{equation}
\begin{aligned}
H_N={}&\sum_{i=1}^{N-1}\left[J\,\mathbf{S}_i\cdot\mathbf{S}_{i+1}+\beta J(\mathbf{S}_i\cdot\mathbf{S}_{i+1})^2\right]\\
&+J_2\sum_{i=1}^{N-2}\mathbf{S}_i\cdot\mathbf{S}_{i+2}\\
&+K\sum_{i=1}^{N-2}\left[(\mathbf{S}_i\cdot\mathbf{S}_{i+1})(\mathbf{S}_{i+1}\cdot\mathbf{S}_{i+2})+\text{h.c.}\right],
\end{aligned}
\label{eq:Hpt}
\end{equation}
with $J\approx2\tau^2/\mathcal{U}$, $\beta J\approx8\tau^4/\mathcal{U}^3$, $J_2\approx79\tau^4/(12\,\mathcal{U}^3)$ and $K\approx-37\tau^4/(12\,\mathcal{U}^3)$. The biquadratic term thus comes with an antiferromagnetic second-neighbor exchange and a ferromagnetic three-spin term of the same order, which are absent in the dimer. All fourth-order terms decrease relative to $J$ as $(\tau/\mathcal{U})^2$.

\paragraph*{Coulomb-driven superexchange} The second contribution stems from the primary hopping $t$ alone, i.e., without any hopping between the zero-energy modes~\cite{Jacob2022}. 
In the basis of molecular orbitals, the Hubbard interaction becomes non-local and can flip the spin of a zero-energy mode while exciting an electron from a doubly occupied to an empty orbital. Since these orbitals extend over both molecules, a zero-energy mode of the other molecule can absorb the excitation by flipping its own spin. In second-order perturbation theory, this gives an exchange $\propto U^2/t$, which is antiferromagnetic for modes on opposite sublattices~\cite{Jacob2022,Saremi2007}. It thus grows with $U$, while the kinetic exchange decreases. The Coulomb-driven exchange is analogous to the RKKY interaction~\cite{Ruderman1954,Kasuya1956,Yosida1957}, with the zero-energy modes in place of magnetic impurities and the other molecular orbitals in place of a Fermi sea.

Many-body calculations have used either the geometrically simplified model or small active spaces of the full model whose error on meV-sized gaps is unclear. In this work, I show that a precise calculation using the density-matrix renormalization group (DMRG) yields gaps with $0.1\meV$ precision for the dimer and about $1\meV$ for the trimer. This is possible due to the bipartiteness of the problem, which makes the exploitation of both the spin-SU(2) and the charge-SU(2) symmetry possible. This corresponds to bond dimensions that are 8$\times$ as large as using U(1) symmetries only, yielding effective bond dimensions $\chi_{\text{eff}}>30{,}000$ even on a laptop. I also discuss the additional exploitation of the $\mathbb{Z}_2$ spatial mirror symmetry for the dimer.

With this precision, $U$ can be determined by comparison with experiment: a single value, $U\approx t$, reproduces the lowest measured gaps of both the dimer and the trimer. It is about half the CAS estimate of $U=1.9t$~\cite{Mishra2021}. Knowing $U$ also settles the relative weight of the two contributions to the exchange: at $U=t$, the kinetic exchange is found to account for 82\% of the singlet--triplet gap of the dimer, and the Coulomb-driven superexchange for 18\%.

\section{Model and method}

\subsection{Hamiltonian}
The $\pi$ electrons of carbon are modelled here by the Hubbard model at half filling,
\begin{equation}
H=-\sum_{i,j,\sigma}t_{ij}\,c^\dagger_{i\sigma}c_{j\sigma}+U\sum_i n_{i\uparrow}n_{i\downarrow},
\label{eq:H}
\end{equation}
with $t_{ij}=t=2.7\,\mathrm{eV}$ between nearest neighbors, $t_{ij}=t_3=0.1t$ between third neighbors, and $t_{ij}=0$ otherwise. $U$ is varied from $0$ to $3t$, which covers the values used for triangulenes in the literature~\cite{Mishra2021,Henriques2023}.

\subsection{DMRG with $\SU_{\rm spin}\times\SU_{\rm charge}$ symmetry}
I employ the density-matrix renormalization group (DMRG)~\cite{White1992}, which is a variational method within the class of tensor-network states: it minimizes the energy over matrix-product states (MPS), which are built along a one-dimensional ordering of the sites. Its accuracy is controlled by the bond dimension $\chi$ (the number of states kept across each cut of this ordering), and the energy is an upper bound that converges as $\chi$ grows.

The Hubbard model conserves the total spin $\mathbf{S}_{\text{tot}}$, an $\SU$ symmetry generated by
\begin{equation}
\begin{split}
S_{\text{tot}}^+&=\sum_i c^\dagger_{i\uparrow}c_{i\downarrow},\quad S_{\text{tot}}^-=(S_{\text{tot}}^+)^\dagger,\\
S_{\text{tot}}^z&=\tfrac12\sum_i\left(n_{i\uparrow}-n_{i\downarrow}\right).
\end{split}
\end{equation}
On a bipartite lattice, it has a second $\SU$ symmetry in the charge sector~\cite{Yang1989,Zhang1990}, generated by the total pseudospin $\mathbf{T}_{\text{tot}}$,
\begin{equation}
\begin{split}
T_{\text{tot}}^+&=\sum_i\epsilon_i\,c^\dagger_{i\uparrow}c^\dagger_{i\downarrow},\quad T_{\text{tot}}^-=(T_{\text{tot}}^+)^\dagger,\\
T_{\text{tot}}^z&=\tfrac12\sum_i\left(n_{i\uparrow}+n_{i\downarrow}-1\right)=\tfrac12(N-L),
\end{split}
\end{equation}
where $\epsilon_i=\pm1$ on sublattice $A$ and $B$, $N$ is the electron number and $L$ the number of sites. This requires that every hopping connect opposite sublattices, which holds for $t$ and $t_3$ (but would fail for $t_2$). The eigenstates are classified by $\Stot$ and $\Ttot$. All computations are at half filling with $\Ttot=0$.

In non-Abelian DMRG~\cite{McCulloch2002}, the states of the MPS are organized into multiplets $(S,T)$ of the spin and pseudospin of the sites on one side of a cut, and the bond dimension $\chi_{\SU}$ counts multiplets rather than states. Each multiplet stands for $(2S+1)(2T+1)$ states, so that $\chi_{\SU}$ multiplets correspond to the effective bond dimension $\chi_{\text{eff}}$ that would be required if only the Abelian $\mathrm{U}(1)\times\mathrm{U}(1)$ subgroup were exploited. For the singlet, $\chi_{\text{eff}}$ is roughly $8\chi_{\SU}$ in practice. A further advantage is that each total spin is a separate ground-state calculation: $\Stot=0,1,2,3$ can be targeted directly.

\subsection{Site order in real space}
A one-dimensional site layout for DMRG is found by minimizing the cutwidth, the largest number of bonds crossing a cut~\cite{Rausch2026} for the graph of the primary hopping $t$, without considering $t_3$. This gives a certified optimal cutwidth of 5 for both dimer and trimer. The resulting enumerations are shown in Fig.~\ref{fig:structures}(a,c), and their cuts and MPO bond dimensions with and without $t_3$ are listed in Table~\ref{tab:mpo}.

\subsection{Convergence protocol}
Since the triangulenes are connected by a narrow bridge, a calculation started from a random state can get stuck in a configuration with the wrong spin on individual triangulenes. To overcome this, I start at the smallest bond dimension with the hoppings between the triangulenes enhanced by a factor of 2, and reduce them to their physical values in steps. Then $\chi_{\SU}$ is increased from 200 to 4000--5000 with single-site DMRG and subspace expansion~\cite{Hubig2015}, starting each bond dimension from the converged state of the previous one. In a few cases, the calculation nevertheless stays in an excited state, which shows up as an outlier in the energy as a function of $U$ or as a sudden drop with increasing $\chi_{\SU}$. These points are recomputed starting from the converged state at a neighboring value of $U$.

The energies are extrapolated linearly in the variance per site, $(\langle H^2\rangle-\langle H\rangle^2)/L$~\cite{Hubig2018}, using the three largest bond dimensions. The error bar is the spread between fits through 2, 3 and 4 points. 

\subsection{Mirror symmetry and its site order}

One can add an additional Abelian quantum number to DMRG that corresponds to a spatial symmetry. In our case, it should also commute with both $\SU$ symmetries. An operation that exchanges the sublattices maps $T_{\text{tot}}^\pm\to-T_{\text{tot}}^\pm$ and does not commute with the charge-$\SU$, so only sublattice-preserving operations can be used. For the dimer, this rules out the $C_2$ rotation and the mirror through the midpoint of the linking bond. However, a reflection about the dimer's long axis preserves the sublattices and maps each triangulene onto itself (cf. Fig.~\ref{fig:structures}(b)). It leaves 8 sites on the axis and maps each of the other 36 sites $i$ onto a partner site $\bar\imath$ on the opposite side of the axis. Each such pair $(i,\bar\imath)$ is replaced by an even and an odd orbital,
\begin{equation}
a_{\pm\sigma}=\frac{1}{\sqrt2}\left(c_{i\sigma}\pm c_{\bar\imath\sigma}\right),
\end{equation}
which gives $\SU\times\SU\times\mathbb{Z}_2$. The additional quantum number is a pseudomomentum $k\in\{0,\pi\}$: each electron in an odd orbital contributes $\pi$, so that $k=0$ ($k=\pi$) corresponds to an even (odd) many-body state under the reflection. 

After the transformation, the Hubbard term is no longer local and creates additional terms between the coupled sites:
\begin{equation}
\begin{split}
U\sum_{j=i,\bar\imath}n_{j\uparrow}n_{j\downarrow}=\frac U2\Big[&\big(n_{+\uparrow}+n_{-\uparrow}\big)\big(n_{+\downarrow}+n_{-\downarrow}\big)\\
&+\big(a^\dagger_{+\uparrow}a_{-\uparrow}+\text{h.c.}\big)\big(a^\dagger_{+\downarrow}a_{-\downarrow}+\text{h.c.}\big)\Big],
\end{split}
\end{equation}
with $n_{\pm \sigma}=a^\dagger_{\pm \sigma}a_{\pm \sigma}$. Besides the on-site repulsion in each orbital, this contains a density--density interaction between the two orbitals, a pair hopping that moves a doubly occupied even orbital to the odd one, and a spin exchange between them. It is therefore desirable to keep these pairs close in the site layout. 
The 18 pairs and 8 axis sites are now set as new units and the cutwidth of the full $t+t_3$ hopping graph between them is minimized. The resulting enumeration (cf. Fig.~\ref{fig:structures}(b)) leads to an MPO that is not significantly larger than in real space (see Table~\ref{tab:mpo}).

The incorporation of the mirror symmetry can be understood as a change of basis in which the states gain an additional quantum number. The MPS tensors get a more fine-grained block structure, which roughly halves the memory at the same bond dimension, so that a higher bond dimension is achievable. However, entanglement is basis-dependent, and it is virtually guaranteed to increase in the more delocalized mirror basis, so that more bond dimension is needed to capture it. Which of the two effects wins is a matter of experimentation. The proper quantity to compare is the energy variance (i.e. state quality) at a fixed memory, for which the mirror basis is found to slightly outperform the real-space approach at large bond dimensions (cf. Fig.~\ref{fig:mirror}(b)).

\begin{table}
\caption{\label{tab:mpo}Hopping graph and Hamiltonian MPO for the three
setups. $L$: number of sites; bonds: non-zero hopping terms; cut: largest
number of hopping terms crossing an MPS bond in the site order used;
$\chi_{\mathrm{MPO}}^{\max}$ and $\bar\chi_{\mathrm{MPO}}$: largest and average
MPO bond dimension.}
\begin{tabular}{llrrrrr}
\hline\hline
system & $t_3/t$ & $L$ & bonds & cut & $\chi_{\mathrm{MPO}}^{\max}$ & $\bar\chi_{\mathrm{MPO}}$ \\
\hline
dimer, real space  & 0   & 44 & 55  & 5  & 6  & 4.7 \\
                   & 0.1 & 44 & 93  & 11 & 10 & 6.7 \\
dimer, mirror      & 0   & 44 & 47  & 7  & 9  & 5.8 \\
                   & 0.1 & 44 & 73  & 10 & 10 & 6.7 \\
trimer, real space & 0   & 66 & 83  & 5  & 6  & 4.7 \\
                   & 0.1 & 66 & 141 & 12 & 10 & 6.4 \\
\hline\hline
\end{tabular}
\end{table}

\section{Results}

\subsection{Convergence and comparison with CAS}

\begin{figure*}[t]
\includegraphics[width=\textwidth]{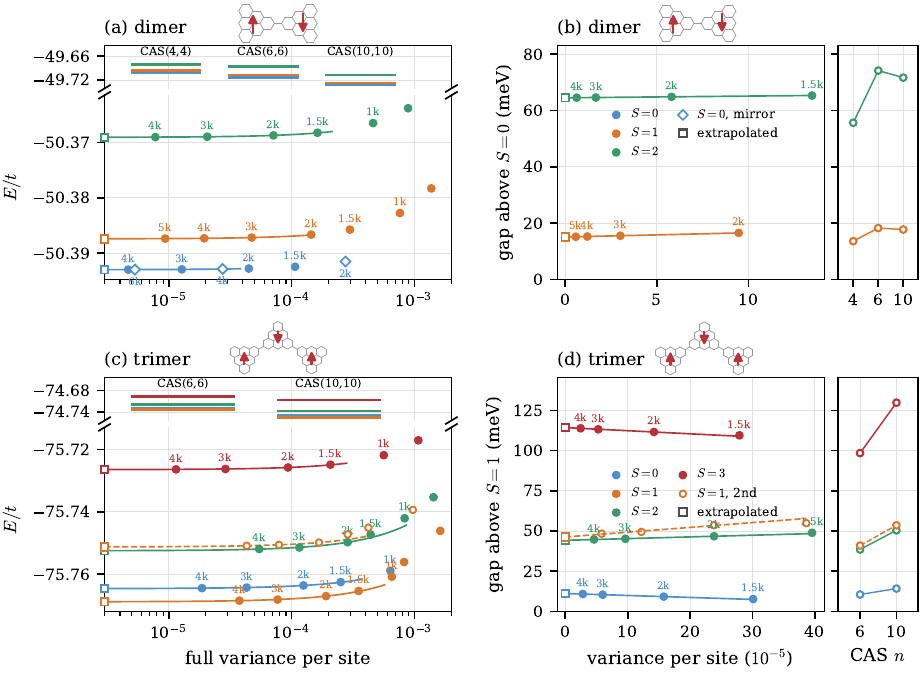}
\caption{Extrapolation at $U=t$, $t_3=0.1t$, (a,b) dimer and (c,d) trimer. (a,c) Energy against the full variance per
site, with linear fits through the three largest $\chi_{\SU}$ (labels: $\chi_{\SU}$ in thousands); open squares at the left edge: the
extrapolated $E_0$. Diamonds in (a): dimer singlet in the mirror basis (not used in the fits). Above the axis break: the
CAS($n,n$) energies. (b,d) Gaps at equal $\chi_{\SU}$ against the mean variance of the two states, extrapolated linearly (open
squares); right strips: the CAS($n,n$) gaps. Open circles and dashed lines in (c,d): the second triplet of the trimer.}
\label{fig:extrap}
\end{figure*}

\begin{figure*}[t]
\includegraphics[width=\textwidth]{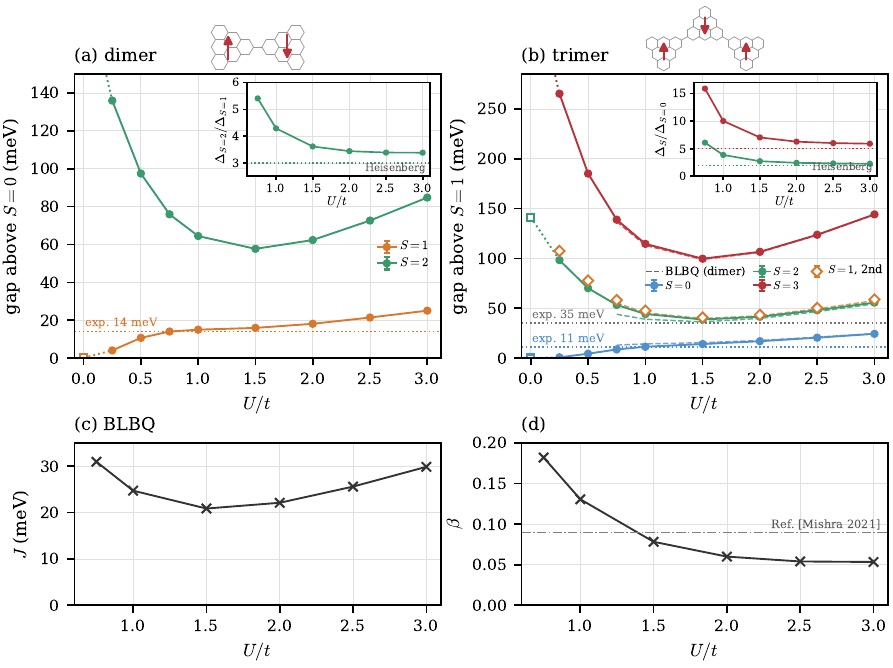}
\caption{Spin gaps against $U$ for (a) the dimer and (b) the trimer (sketches: the molecules with antiparallel spins-1 of the triangulenes); open squares: exact values at $U=0$ (dimer quintet $200\meV$, trimer septet $386\meV$, off scale); dotted horizontal lines: measured excitation energies \cite{Mishra2020,Mishra2021}; open diamonds in (b): second triplet of the trimer; dashed in (b): BLBQ model with $J$ and $\beta$ from the dimer. Insets: gap ratios; dotted: Heisenberg values (dimer 3; trimer 2 and 5). (c) $J$ and (d) $\beta$ of the BLBQ model from the two dimer gaps; dash-dotted: $\beta=0.09$ of Ref.~\onlinecite{Mishra2021}.}
\label{fig:gaps}
\end{figure*}

Figure~\ref{fig:extrap}(a,c) shows the extrapolation at $U=t$, close to the value that reproduces the experiments. Over the three largest $\chi_{\SU}$, the energy is linear in the variance, and the dimer singlet computed in the mirror basis falls on the same line. At $\chi_{\SU}=4000$, the energies lie only $0.1$--$0.3\meV$ (dimer) and $0.2$--$1.5\meV$ (trimer) above the extrapolated values, so the extrapolation is a small correction. The resulting gaps are listed in Table~\ref{tab:gaps}. They are accurate to within $0.1\meV$ for the dimer and $0.3$--$1.3\meV$ for the trimer. All extrapolated energies and gaps are listed in Appendix~\ref{app:energies}.

\begin{table}
\caption{\label{tab:gaps}Spin gaps $\Delta_{SS'}$ (meV) at $U=t$, $t_3=0.1t$: extrapolated DMRG and CAS($n$,$n$); $\Delta_{11'}$: second triplet of the trimer.}
\begin{tabular}{llrrrr}
\hline\hline
 & & DMRG & CAS(4,4) & CAS(6,6) & CAS(10,10) \\
\hline
dimer  & $\Delta_{01}$ & $15.0\pm0.1$  & 13.6 & 18.2 & 17.7 \\
       & $\Delta_{02}$ & $64.5\pm0.1$  & 55.6 & 74.2 & 71.7 \\
trimer & $\Delta_{10}$ & $11.4\pm0.3$  & --   & 10.5 & 14.2 \\
       & $\Delta_{12}$ & $44.3\pm1.3$  & --   & 38.5 & 50.5 \\
       & $\Delta_{13}$ & $114.6\pm0.3$ & --   & 98.5 & 129.8 \\
       & $\Delta_{11'}$ & $47.6\pm1.8$ & --   & 41.0 & 53.6 \\
\hline\hline
\end{tabular}
\end{table}

For comparison, the CAS($n$,$n$) energies of the same Hamiltonian are computed, with $n$ electrons in the $n$ orbitals of the hopping matrix closest to zero energy, as in Refs.~\onlinecite{Mishra2021,Henriques2023}. The lower orbitals are kept doubly occupied, so the CAS state is a variational state of the full model. The smallest active space, CAS(4,4) for the dimer, contains just the zero-energy modes, and the obtained gaps agree with Ref.~\onlinecite{Henriques2023}. The total CAS energies are far off: they lie about $1.8\,$eV (dimer) and $2.7\,$eV (trimer) above DMRG, more than 100 times the lowest gaps, and larger active spaces reduce this error by only a few percent. The gaps are still of the right size because the error is nearly the same for all $\Stot$ and mostly cancels. This cancellation is not controlled, however, and the gaps do not converge with $n$ (see Table~\ref{tab:gaps} and the right strips in Fig.~\ref{fig:extrap}(b,d)): for the trimer, CAS(6,6) lies below DMRG and CAS(10,10) above it. The CAS gaps thus scatter by 10--25\% around the DMRG values, depending on which orbitals are included. Correlations outside the zero-energy modes change the gaps at this level, and only a calculation in the full space, such as DMRG, resolves them at the meV scale.

\subsection{Real-space versus mirror basis}

\begin{figure*}[t]
\includegraphics[width=\textwidth]{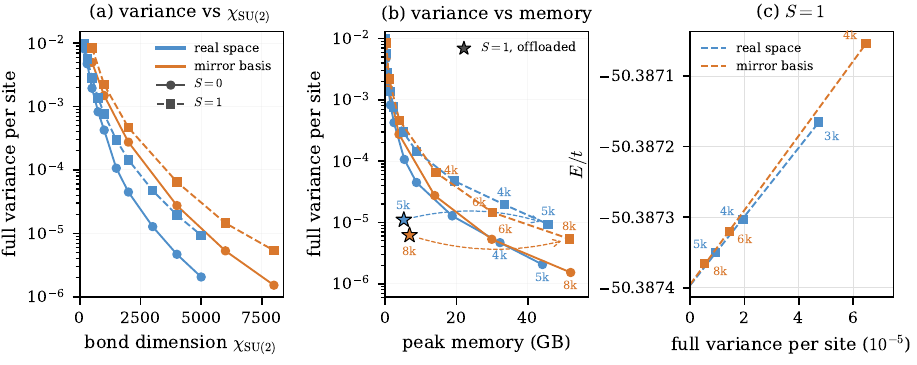}
\caption{Dimer, real space [$\SU\times\SU$, blue] against mirror basis [$\SU\times\SU\times\mathbb{Z}_2$,
orange]. (a) Variance per site against $\chi_{\SU}$; (b) against the
peak memory of the run; stars: sites where no local optimization is performed are offloaded to disk; (c) extrapolation of the triplet in both bases.
The labels show the bond dimension $\chi_{\text{SU(2)}}$ in thousands.
}
\label{fig:mirror}
\end{figure*}

Figure~\ref{fig:mirror} compares the two bases for the dimer. Both pseudomomenta were targeted at $U=t$, and the lowest state has $k=0$ for $\Stot=0$, $1$ and $2$. The lowest states with $k=\pi$ lie at least $0.2\,$eV higher, far above the spin gaps. All mirror-basis results shown are therefore for $k=0$. At equal $\chi_{\SU}$, the variance in the mirror basis is three to six times larger (cf. Fig.~\ref{fig:mirror}(a)), i.e. the mirror basis is more strongly entangled. At equal memory, the finer block structure compensates for this (cf. Fig.~\ref{fig:mirror}(b)), and at large bond dimensions the mirror basis is marginally better: The largest runs reach $\chi_{\SU}=8000$ in the mirror basis and $\chi_{\SU}=5000$ in real space, with variances per site of $5.4\times10^{-6}$ and $9.3\times10^{-6}$ for the triplet at $U=t$. Both extrapolate to $E_0=-50.38740t$ and agree to within $10^{-6}t$ (cf. Fig.~\ref{fig:mirror}(c)), so the extrapolated energies do not depend on the basis. Offloading the inactive tensors to disk lowers the memory further: the triplet at $U=t$ reaches $\chi_{\SU}=8000$ in the mirror basis with $\sim7\,$GB of RAM and $\chi_{\SU}=5000$ in real space with just $\sim5\,$GB (stars in Fig.~\ref{fig:mirror}(b)). The computations are thus time-limited rather than memory-limited.

\subsection{\label{sec:gaps}Gaps and the effective spin model}

Figure~\ref{fig:gaps}(a,b) shows the gaps of the dimer and the trimer against $U$. For two spins-1, the BLBQ model is the most general $\SU$-invariant coupling, and its dimer gaps are $\Delta_{01}=J(1-3\beta)$ and $\Delta_{02}=3J(1-\beta)$. They fix $J$ and $\beta$ exactly, and the deviation from the Heisenberg model is best seen in the ratio $\Delta_{02}/\Delta_{01}$, which equals 3 for $\beta=0$ (Fig.~\ref{fig:gaps}(a), inset). We can see that the ratio approaches 3 from above for increasing $U$, i.e. the biquadratic term is large at weak coupling and decreases with $U$ (Fig.~\ref{fig:gaps}(d)). While $\Delta_{01}$ increases monotonically with $U$, $\Delta_{02}$ and $J$ have a minimum near $U=1.5t$, with $J=20.9\meV$ and $\beta=0.078$ (see Fig.~\ref{fig:gaps}(c)).

\begin{figure}[t]
\includegraphics[width=\columnwidth]{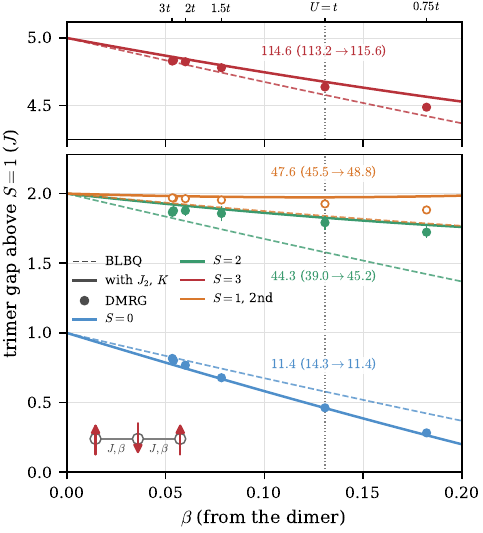}
\caption{\label{fig:blbq}
Trimer gaps in units of $J$ against $\beta$ for the BLBQ chain of three spins-1 (dashed) and with the additional terms $J_2$ and $K$ of Eq.~\eqref{eq:Hpt}, which are fixed by $J$ and $\beta$ (solid). Symbols: DMRG gaps divided by $J$ of the dimer and placed at its $\beta$ for the same $U$ (top axis; open: second triplet). Numbers: gaps at $U=t$ in meV from DMRG and, in brackets, from the BLBQ model without $\rightarrow$ with $J_2$ and $K$.}
\end{figure}

The lowest measured excitations determine $U$ and thereby the parameters of the effective spin model. The dimer gap of $14\meV$~\cite{Mishra2020} is reached at $U=0.75t$, but the gap depends only weakly on $U$ there ($15.0\meV$ at $U=t$ and $16.0\meV$ at $1.5t$), so the dimer alone does not fix $U$ well. The lowest trimer gap increases much faster, from $8.7\meV$ at $U=0.75t$ to $14.2\meV$ at $1.5t$, and matches the measured $11\meV$~\cite{Mishra2021} at $U\approx t$ ($11.4\meV$). This value is therefore used in the following, keeping in mind that the model contains no screening by the substrate. At $U=t$, the two dimer gaps then give $J=24.7\meV$ and $\beta=0.131$ (cf. Fig.~\ref{fig:gaps}(c,d)). This differs from $J=18\meV$ and $\beta=0.09$ used for the chains in Ref.~\onlinecite{Mishra2021}, which were obtained from the geometrically simplified four-site model rather than from the full model. In the full model, $\beta=0.09$ would require $U\approx1.4t$ (see the dash-dotted line in Fig.~\ref{fig:gaps}(d)), where the trimer gap is already about $14\meV$ instead of the measured $11\meV$. 

The dimer fixes $J$ and $\beta$, but the spin model of the trimer contains two further terms, the second-neighbor exchange $J_2$ and the three-spin term $K$ of Eq.~\eqref{eq:Hpt}. Their importance can be read off from the DMRG gaps of the trimer. Without them, the BLBQ chain of three spins with $J$ and $\beta$ of the dimer (dashed lines in Figs.~\ref{fig:gaps}(b) and \ref{fig:blbq}) gives a singlet gap that is 25\% too high at $U=t$ ($14.3$ against $11.4\meV$) and a quintet gap that is 12\% too low ($39.0$ against $44.3\meV$). According to Eq.~\eqref{eq:Hpt}, both terms are fixed by the dimer as well, $J_2=(79/96)\beta J$ and $K=-(37/96)\beta J$. Including them (solid lines in Fig.~\ref{fig:blbq}) gives $11.4$, $45.2$ and $115.6\meV$ for the singlet, quintet and septet gaps, within 2\% of the DMRG values ($11.4$, $44.3$ and $114.6\meV$) without any free parameter.

The second measured excitation of the trimer at $35\meV$ could be either the quintet or the second triplet. The latter is computed for all $U$ by projecting out the ground state. At $U=t$, the two lie close together, at $\Delta_{12}=44.3\pm1.3\meV$ and $\Delta_{11'}=47.6\pm1.8\meV$ (cf. Table~\ref{tab:gaps} and Fig.~\ref{fig:gaps}(b)). This is expected from the spin model: in the Heisenberg limit, both have the same energy $2J$, and the additional terms split them only slightly (cf. Fig.~\ref{fig:blbq}). The measured excitation can therefore not be assigned to either of them, and both lie about $10\meV$ above it.

\subsection{\label{sec:mech_exchange}Mechanism of the exchange}

\begin{figure}[t]
\includegraphics[width=\columnwidth]{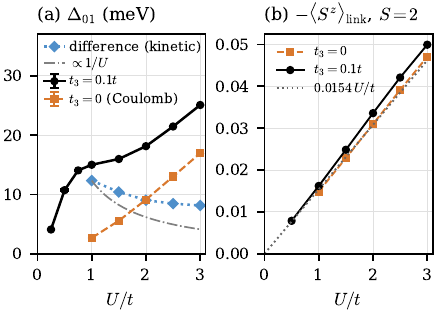}
\caption{Contributions to the dimer exchange. (a) Extrapolated singlet--triplet gap $\Delta_{01}$ with $t_3=0.1t$ and $t_3=0$ (Coulomb-driven superexchange), and their difference (kinetic exchange). (b) Moment on a link atom in the quintet, opposite to that of the molecule ($\chi_{\SU}=4000$).}
\label{fig:mech}
\end{figure}

\begin{figure}[t]
\includegraphics[width=\columnwidth]{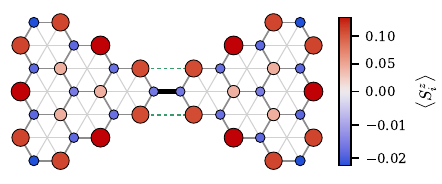}
\caption{Spin density $\langle S^z_i\rangle$ of the dimer quintet at $U=t$, $t_3=0.1t$ ($\chi_{\SU}=4000$). Majority sites carry
the moment; minority sites, including the two link atoms, carry a small opposite moment.}
\label{fig:spin}
\end{figure}

The zero-energy modes live on the majority sublattice of each triangulene, whereas the linking bond joins two minority atoms, on which they vanish (cf. Fig.~\ref{fig:levels}, middle row). 
At $U=0$ and $t_3=0$, the linking bond therefore has no matrix element between the zero-energy modes, and the singlet and the triplet are degenerate. There are two ways to lift this degeneracy. First, the $t_3$ bonds across the link connect majority atoms of both triangulenes and give the zero-energy modes an effective hopping $\tau$, which leads to a kinetic exchange $J\approx2\tau^2/\mathcal{U}$ (cf. Eq.~\eqref{eq:Hpt})~\cite{Henriques2023}. Second, the Hubbard interaction correlates the spins on the minority sites antiferromagnetically with the spin of their own triangulene. This does not require large $U$: The correlations set in at any $U>0$ and grow with $U$, up to the Mott limit $U\gg t$, where each site carries a localized spin-1/2 and neighboring spins are coupled by the superexchange $4t^2/U$. In a state with $S^z=\Stot$, such as the quintet, this effect shows up as a small opposite moment on the minority sites (cf. Fig.~\ref{fig:spin} for $U=t$). The spin of each link atom is thus opposite to that of its own triangulene. Since the linking bond favors antiparallel spins on the two link atoms, the spins of the two triangulenes are then also antiparallel (schematically $\Uparrow\downarrow\!-\!\uparrow\Downarrow$, with double arrows: total spin of each triangulene, single arrows: spin of its link atom), i.e., coupled antiferromagnetically. This is the Coulomb-driven superexchange of Ref.~\onlinecite{Jacob2022}, seen in real space rather than in molecular orbitals.

The Coulomb-driven superexchange can be isolated by setting $t_3=0$, so that the kinetic exchange is absent, and any remaining gap must come from the interaction acting through the linking bond. The singlet--triplet gap indeed still opens (cf. Fig.~\ref{fig:mech}(a)) and grows with $U$. The opposite moment on the link atoms in the quintet grows as well, linearly in $U$ (cf. Fig.~\ref{fig:mech}(b)).
Taking the two contributions as additive, as found in Ref.~\onlinecite{Jacob2022}, the difference between the gaps with and without $t_3$ (cf. Fig.~\ref{fig:mech}(a)) is the kinetic exchange: it decreases with $U$, from $12.4\meV$ at $U=t$ to $8.1\meV$ at $3t$, more slowly than $1/U$. The Coulomb-driven share of the gap grows from 18\% at $U=t$ to 50\% at $2t$ and 68\% at $3t$. The two contributions depend oppositely on $U$, which explains why the dimer gap changes so little around $U=t$ and does not fix $U$ well in Sec.~\ref{sec:gaps}.

Note that Ref.~\onlinecite{Saleem2024} uses different model parameters, namely a much smaller $t_3=0.07\,$eV (instead of $0.1t=0.27\,$eV used here) and a long-range Coulomb interaction. There, the kinetic exchange is too small to explain the antiferromagnetic coupling, which is attributed to superexchange via the link instead.

\section{Conclusion}

The low-lying spin gaps of the triangulene dimer and trimer in the full Hubbard model have been computed with DMRG, to within $0.1\meV$ for the dimer and about $1\meV$ for the trimer. This precision rests on the bipartiteness of the lattice, which allows the use of both spin and charge $\SU$ symmetry. For the dimer, the mirror symmetry gives an additional small gain at fixed memory. Small active spaces do not reach this precision: CAS($n$,$n$) gaps scatter by 10--25\% around the DMRG values and do not converge with $n$.

Comparison with the lowest measured excitations gives $U\approx t$. This value is mainly fixed by the trimer, since the dimer gap depends only weakly on $U$ (cf. Fig.~\ref{fig:gaps}(a)). The reason is that the exchange has two contributions with opposite dependence on $U$: a kinetic exchange through $t_3$, which decreases with $U$, and a Coulomb-driven superexchange through the linking bond, which grows with $U$. At $U=t$, they account for 82\% and 18\% of the dimer gap, respectively, and they become equal at $U\approx2t$.

The dimer also fixes the spin model of the trimer, since its $J$ and $\beta$ determine the second-neighbor exchange and the three-spin term of Eq.~\eqref{eq:Hpt}~\cite{Henriques2023}. At $U=t$, this model reproduces the DMRG gaps of the trimer to within 2\% without any free parameter. The two additional terms ($J_2$ and $K$) are not negligible: They lower the singlet gap from $14.3$ to $11.4\meV$. The measured trimer excitation at $35\meV$ remains unexplained: the closest levels, the nearly degenerate quintet and second triplet, lie close to each other and about $10\meV$ higher.

The same approach can be extended to other geometries. Longer open chains remain linear, so that the cutwidth of the site order stays the same and the gapped Haldane chain limits the entanglement across each cut. They would show whether the spin model of Eq.~\eqref{eq:Hpt} with the dimer parameters also describes the chain spectra of Ref.~\onlinecite{Mishra2021}. Triangulenes coupled through a benzene ring, either in a straight (para) or in a bent (meta) geometry~\cite{Jacob2022,Turco2024}, the latter with ferromagnetic exchange, remain bipartite, of similar size and can be studied with the same method. The nanostar~\cite{Hieulle2021}, a ring of six triangulenes, is also bipartite, but its periodic geometry makes it harder for DMRG.

\appendix
\section{Energies and gaps}
\label{app:energies}

Tables~\ref{tab:energies} and~\ref{tab:gapsU} list the extrapolated energies and gaps shown in Figs.~\ref{fig:extrap}, \ref{fig:gaps} and~\ref{fig:mech}. Each energy is a linear fit in the variance over the three largest $\chi_{\SU}$. The error is the spread between the fits over two, three and four points. Tables~\ref{tab:raw} and~\ref{tab:raw0} list the unextrapolated energies and variances from which they are extrapolated.

\begin{table*}
\caption{Extrapolated total energies $E/t$ of the lowest state with spin $\Stot$ ($\Stot=1'$: second triplet). The number in parentheses is the error in units of the last digit.}
\label{tab:energies}
\begin{ruledtabular}
\begin{tabular}{lcccccccc}
 & \multicolumn{3}{c}{dimer} & \multicolumn{5}{c}{trimer}\\
$U/t$ & $\Stot=0$ & $\Stot=1$ & $\Stot=2$ & $\Stot=0$ & $\Stot=1$ & $\Stot=1'$ & $\Stot=2$ & $\Stot=3$\\
\hline
\multicolumn{9}{l}{$t_3=0.1t$}\\
$0.25$ & $-57.88401(2)$ & $-57.88249(3)$ & $-57.83364(2)$ & $-87.02375(5)$ & $-87.02406(7)$ & $-86.98444(54)$ & $-86.98765(38)$ & $-86.92580(3)$\\
$0.5$ & $-55.29461(1)$ & $-55.29064(4)$ & $-55.25851(2)$ & $-83.12951(5)$ & $-83.13116(8)$ & $-83.10361(125)$ & $-83.10517(38)$ & $-83.06260(3)$\\
$0.75$ & $-52.79811(1)$ & $-52.79291(4)$ & $-52.76998(2)$ & $-79.37718(5)$ & $-79.38042(9)$ & $-79.36019(136)$ & $-79.36066(39)$ & $-79.32897(3)$\\
$1$ & $-50.39296(1)$ & $-50.38740(2)$ & $-50.36909(2)$ & $-75.76465(4)$ & $-75.76888(8)$ & $-75.75125(58)$ & $-75.75248(40)$ & $-75.72642(3)$\\
$1.5$ & $-45.85626(1)$ & $-45.85034(2)$ & $-45.83489(2)$ & $-68.95319(3)$ & $-68.95843(8)$ & $-68.94372(76)$ & $-68.94408(37)$ & $-68.92149(3)$\\
$2$ & $-41.68940(1)$ & $-41.68268(3)$ & $-41.66631(2)$ & $-62.69640(6)$ & $-62.70269(8)$ & $-62.68675(61)$ & $-62.68732(25)$ & $-62.66319(3)$\\
$2.5$ & $-37.90109(1)$ & $-37.89314(3)$ & $-37.87418(2)$ & $-57.00602(6)$ & $-57.01363(7)$ & $-56.99503(46)$ & $-56.99583(15)$ & $-56.96779(3)$\\
$3$ & $-34.49790(1)$ & $-34.48861(2)$ & $-34.46650(2)$ & $-51.89204(2)$ & $-51.90107(6)$ & $-51.87933(17)$ & $-51.88044(9)$ & $-51.84767(3)$\\
\hline
\multicolumn{9}{l}{$t_3=0$}\\
$1$ & $-51.85384(1)$ & $-51.85286(2)$ & $-51.85078(1)$ & $-77.96718(2)$ & $-77.96821(4)$ & $-77.96615(62)$ & $-77.96636(25)$ & $-77.96303(2)$\\
$1.5$ & $-47.28635(1)$ & $-47.28429(2)$ & $-47.27989(1)$ & $-71.11150(2)$ & $-71.11356(9)$ & $-71.10951(34)$ & $-71.10937(26)$ & $-71.10267(2)$\\
$2$ & $-43.06481(1)$ & $-43.06144(2)$ & $-43.05411(1)$ & $-64.77281(2)$ & $-64.77614(5)$ & $-64.76895(31)$ & $-64.76903(25)$ & $-64.75806(2)$\\
$2.5$ & $-39.19667(1)$ & $-39.19185(2)$ & $-39.18118(1)$ & $-58.96228(2)$ & $-58.96700(5)$ & $-58.95646(30)$ & $-58.95672(12)$ & $-58.94083(2)$\\
$3$ & $-35.68800(1)$ & $-35.68172(1)$ & $-35.66760(1)$ & $-53.68934(1)$ & $-53.69547(4)$ & $-53.68152(14)$ & $-53.68196(7)$ & $-53.66096(2)$\\
\end{tabular}
\end{ruledtabular}
\end{table*}

\begin{table*}
\caption{Gaps $\Delta_{SS'}$ in meV from the energies of Table~\ref{tab:energies}; $U=0$: exact.}
\label{tab:gapsU}
\begin{ruledtabular}
\begin{tabular}{lcccccc}
 & \multicolumn{2}{c}{dimer} & \multicolumn{4}{c}{trimer}\\
$U/t$ & $\Delta_{01}$ & $\Delta_{02}$ & $\Delta_{10}$ & $\Delta_{12}$ & $\Delta_{13}$ & $\Delta_{11'}$\\
\hline
\multicolumn{7}{l}{$t_3=0.1t$}\\
$0$ & $0.20$ & $200.19$ & $0.00$ & $141.35$ & $386.24$ & --\\
$0.25$ & $4.1\pm0.1$ & $136.0\pm0.1$ & $0.8\pm0.3$ & $98.3\pm1.2$ & $265.3\pm0.2$ & $107.0\pm1.6$\\
$0.5$ & $10.7\pm0.1$ & $97.5\pm0.1$ & $4.5\pm0.3$ & $70.2\pm1.2$ & $185.1\pm0.3$ & $74.4\pm3.6$\\
$0.75$ & $14.0\pm0.1$ & $75.9\pm0.1$ & $8.7\pm0.3$ & $53.3\pm1.3$ & $138.9\pm0.3$ & $54.6\pm3.9$\\
$1$ & $15.0\pm0.1$ & $64.5\pm0.1$ & $11.4\pm0.3$ & $44.3\pm1.3$ & $114.6\pm0.3$ & $47.6\pm1.8$\\
$1.5$ & $16.0\pm0.1$ & $57.7\pm0.1$ & $14.2\pm0.3$ & $38.8\pm1.2$ & $99.7\pm0.3$ & $39.7\pm2.2$\\
$2$ & $18.1\pm0.1$ & $62.4\pm0.1$ & $17.0\pm0.3$ & $41.5\pm0.9$ & $106.7\pm0.3$ & $43.0\pm1.8$\\
$2.5$ & $21.4\pm0.1$ & $72.6\pm0.1$ & $20.5\pm0.3$ & $48.0\pm0.6$ & $123.8\pm0.3$ & $50.2\pm1.4$\\
$3$ & $25.1\pm0.1$ & $84.8\pm0.1$ & $24.4\pm0.2$ & $55.7\pm0.4$ & $144.2\pm0.2$ & $58.7\pm0.6$\\
\hline
\multicolumn{7}{l}{$t_3=0$}\\
$1$ & $2.7\pm0.1$ & $8.3\pm0.1$ & $2.8\pm0.1$ & $5.0\pm0.7$ & $14.0\pm0.1$ & $5.6\pm1.8$\\
$1.5$ & $5.6\pm0.1$ & $17.4\pm0.1$ & $5.6\pm0.3$ & $11.3\pm0.9$ & $29.4\pm0.3$ & $10.9\pm1.1$\\
$2$ & $9.1\pm0.1$ & $28.9\pm0.1$ & $9.0\pm0.1$ & $19.2\pm0.8$ & $48.8\pm0.2$ & $19.4\pm1.0$\\
$2.5$ & $13.0\pm0.1$ & $41.8\pm0.1$ & $12.8\pm0.1$ & $27.8\pm0.4$ & $70.7\pm0.2$ & $28.5\pm0.9$\\
$3$ & $16.9\pm0.1$ & $55.1\pm0.1$ & $16.5\pm0.1$ & $36.5\pm0.3$ & $93.2\pm0.1$ & $37.7\pm0.5$\\
\end{tabular}
\end{ruledtabular}
\end{table*}

\begin{table*}
\caption{Unextrapolated energies $E/t$ and, in square brackets, full variances per site in units of $10^{-5}$ for each bond dimension $\chi_{\SU}$, at $t_3=0.1t$; $\chi_{\text{eff}}$: effective bond dimension of the dimer singlet.}
\label{tab:raw}
\scriptsize\setlength{\tabcolsep}{0.8pt}
\begin{ruledtabular}
\begin{tabular}{llcccccccc}
 & & \multicolumn{3}{c}{dimer} & \multicolumn{5}{c}{trimer}\\
$\chi_{\SU}$ & $\chi_{\text{eff}}$ & $\Stot=0$ & $\Stot=1$ & $\Stot=2$ & $\Stot=0$ & $\Stot=1$ & $\Stot=1'$ & $\Stot=2$ & $\Stot=3$\\
\hline
\multicolumn{10}{l}{$U=0.25t$}\\
$2000$ & $16$k & $-57.88369\,[6.5]$ & $-57.88188\,[11]$ & $-57.83330\,[7.0]$ & $-87.02267\,[13]$ & $-87.02260\,[17]$ & $-86.97947\,[48]$ & $-86.98384\,[40]$ & $-86.92512\,[9.3]$\\
$3000$ & $22$k & $-57.88392\,[1.9]$ & $-57.88230\,[3.7]$ & $-57.83355\,[2.0]$ & $-87.02339\,[4.6]$ & $-87.02354\,[6.3]$ & $-86.98236\,[21]$ & $-86.98613\,[17]$ & $-86.92560\,[2.8]$\\
$4000$ & $30$k & $-57.88397\,[0.70]$ & $-57.88241\,[1.5]$ & $-57.83360\,[0.73]$ & $-87.02358\,[2.0]$ & $-87.02381\,[2.8]$ & $-86.98330\,[10]$ & $-86.98686\,[7.8]$ & $-86.92572\,[1.1]$\\
\hline
\multicolumn{10}{l}{$U=0.5t$}\\
$2000$ & $16$k & $-55.29433\,[5.7]$ & $-55.28988\,[14]$ & $-55.25817\,[7.0]$ & $-83.12836\,[14]$ & $-83.12939\,[20]$ & $-83.09720\,[34]$ & $-83.10175\,[35]$ & $-83.06192\,[9.2]$\\
$3000$ & $22$k & $-55.29453\,[1.6]$ & $-55.29040\,[4.6]$ & $-55.25842\,[2.0]$ & $-83.12911\,[4.9]$ & $-83.13049\,[7.6]$ & $-83.09994\,[24]$ & $-83.10380\,[15]$ & $-83.06240\,[2.8]$\\
$4000$ & $31$k & $-55.29457\,[0.61]$ & $-55.29053\,[1.9]$ & $-55.25847\,[0.74]$ & $-83.12932\,[2.2]$ & $-83.13082\,[3.6]$ & $-83.10113\,[12]$ & $-83.10445\,[7.0]$ & $-83.06251\,[1.1]$\\
\hline
\multicolumn{10}{l}{$U=0.75t$}\\
$2000$ & $16$k & $-52.79787\,[5.0]$ & $-52.79211\,[15]$ & $-52.76964\,[7.0]$ & $-79.37607\,[14]$ & $-79.37855\,[20]$ & $-79.35429\,[27]$ & $-79.35764\,[31]$ & $-79.32829\,[9.3]$\\
$3000$ & $23$k & $-52.79804\,[1.4]$ & $-52.79265\,[4.8]$ & $-52.76989\,[2.0]$ & $-79.37680\,[4.7]$ & $-79.37969\,[8.0]$ & $-79.35706\,[19]$ & $-79.35948\,[13]$ & $-79.32877\,[2.9]$\\
$4000$ & $31$k & $-52.79808\,[0.53]$ & $-52.79279\,[2.0]$ & $-52.76994\,[0.76]$ & $-79.37700\,[2.1]$ & $-79.38004\,[3.9]$ & $-79.35798\,[9.4]$ & $-79.36004\,[6.1]$ & $-79.32888\,[1.1]$\\
\hline
\multicolumn{10}{l}{$U=t$}\\
$2000$ & $16$k & $-50.39275\,[4.5]$ & $-50.38664\,[14]$ & $-50.36874\,[7.1]$ & $-75.76364\,[13]$ & $-75.76706\,[19]$ & $-75.74722\,[29]$ & $-75.74974\,[29]$ & $-75.72574\,[9.3]$\\
$3000$ & $23$k & $-50.39291\,[1.3]$ & $-50.38717\,[4.7]$ & $-50.36899\,[2.1]$ & $-75.76431\,[4.3]$ & $-75.76817\,[7.7]$ & $-75.74985\,[17]$ & $-75.75143\,[12]$ & $-75.72622\,[2.9]$\\
$4000$ & $31$k & $-50.39294\,[0.47]$ & $-50.38730\,[1.9]$ & $-50.36905\,[0.78]$ & $-75.76449\,[1.9]$ & $-75.76851\,[3.8]$ & $-75.75060\,[7.9]$ & $-75.75193\,[5.5]$ & $-75.72634\,[1.1]$\\
$5000$ & $39$k & $-50.39295\,[0.21]$ & $-50.38735\,[0.93]$ & -- & -- & -- & $-75.75088\,[4.3]$ & -- & --\\
\hline
\multicolumn{10}{l}{$U=1.5t$}\\
$2000$ & $16$k & $-45.85607\,[3.9]$ & $-45.84965\,[13]$ & $-45.83453\,[7.3]$ & $-68.95206\,[14]$ & $-68.95681\,[17]$ & $-68.93988\,[31]$ & $-68.94169\,[26]$ & $-68.92079\,[9.5]$\\
$3000$ & $23$k & $-45.85621\,[1.1]$ & $-45.85014\,[4.3]$ & $-45.83478\,[2.1]$ & $-68.95291\,[3.5]$ & $-68.95780\,[6.9]$ & $-68.94223\,[14]$ & $-68.94319\,[10]$ & $-68.92128\,[3.0]$\\
$4000$ & $31$k & $-45.85624\,[0.39]$ & $-45.85026\,[1.8]$ & $-45.83484\,[0.82]$ & $-68.95306\,[1.5]$ & $-68.95810\,[3.3]$ & $-68.94283\,[6.4]$ & $-68.94363\,[4.7]$ & $-68.92140\,[1.2]$\\
$5000$ & -- & -- & $-45.85030\,[0.84]$ & -- & -- & -- & -- & -- & --\\
\hline
\multicolumn{10}{l}{$U=2t$}\\
$2000$ & $16$k & $-41.68924\,[3.4]$ & $-41.68205\,[12]$ & $-41.66595\,[7.3]$ & $-62.69570\,[9.4]$ & $-62.70125\,[16]$ & $-62.68368\,[33]$ & $-62.68519\,[25]$ & $-62.66249\,[9.5]$\\
$3000$ & $23$k & $-41.68936\,[0.95]$ & $-41.68249\,[4.0]$ & $-41.66620\,[2.2]$ & $-62.69619\,[3.0]$ & $-62.70215\,[6.2]$ & $-62.68568\,[12]$ & $-62.68656\,[9.2]$ & $-62.66297\,[3.0]$\\
$4000$ & $31$k & $-41.68938\,[0.34]$ & $-41.68260\,[1.6]$ & $-41.66626\,[0.85]$ & $-62.69631\,[1.2]$ & $-62.70241\,[2.9]$ & $-62.68620\,[5.5]$ & $-62.68694\,[4.1]$ & $-62.66309\,[1.2]$\\
\hline
\multicolumn{10}{l}{$U=2.5t$}\\
$2000$ & $16$k & $-37.90095\,[3.0]$ & $-37.89259\,[11]$ & $-37.87385\,[7.1]$ & $-57.00543\,[8.2]$ & $-57.01238\,[14]$ & $-56.99255\,[30]$ & $-56.99396\,[23]$ & $-56.96713\,[9.2]$\\
$3000$ & $23$k & $-37.90105\,[0.83]$ & $-37.89297\,[3.5]$ & $-37.87408\,[2.2]$ & $-57.00584\,[2.5]$ & $-57.01317\,[5.5]$ & $-56.99418\,[11]$ & $-56.99518\,[8.3]$ & $-56.96759\,[2.9]$\\
$4000$ & $31$k & $-37.90107\,[0.29]$ & $-37.89307\,[1.4]$ & $-37.87414\,[0.85]$ & $-57.00594\,[1.0]$ & $-57.01340\,[2.5]$ & $-56.99462\,[4.8]$ & $-56.99551\,[3.7]$ & $-56.96770\,[1.2]$\\
\hline
\multicolumn{10}{l}{$U=3t$}\\
$2000$ & $16$k & $-34.49779\,[2.5]$ & $-34.48815\,[9.7]$ & $-34.46619\,[6.5]$ & $-51.89157\,[6.9]$ & $-51.90004\,[13]$ & $-51.87731\,[26]$ & $-51.87887\,[20]$ & $-51.84707\,[8.6]$\\
$3000$ & $23$k & $-34.49787\,[0.69]$ & $-34.48848\,[3.0]$ & $-34.46641\,[2.0]$ & $-51.89190\,[2.1]$ & $-51.90071\,[4.7]$ & $-51.87865\,[9.1]$ & $-51.87990\,[7.1]$ & $-51.84748\,[2.7]$\\
$4000$ & $31$k & $-34.49789\,[0.24]$ & $-34.48855\,[1.2]$ & $-34.46646\,[0.79]$ & $-51.89198\,[0.82]$ & $-51.90090\,[2.0]$ & $-51.87901\,[4.0]$ & $-51.88019\,[3.1]$ & $-51.84759\,[1.1]$\\
\end{tabular}
\end{ruledtabular}
\end{table*}

\begin{table*}
\caption{Unextrapolated energies $E/t$ and, in square brackets, full variances per site in units of $10^{-5}$ for each bond dimension $\chi_{\SU}$, at $t_3=0$; $\chi_{\text{eff}}$: effective bond dimension of the dimer singlet.}
\label{tab:raw0}
\scriptsize\setlength{\tabcolsep}{0.8pt}
\begin{ruledtabular}
\begin{tabular}{llcccccccc}
 & & \multicolumn{3}{c}{dimer} & \multicolumn{5}{c}{trimer}\\
$\chi_{\SU}$ & $\chi_{\text{eff}}$ & $\Stot=0$ & $\Stot=1$ & $\Stot=2$ & $\Stot=0$ & $\Stot=1$ & $\Stot=1'$ & $\Stot=2$ & $\Stot=3$\\
\hline
\multicolumn{10}{l}{$U=t$}\\
$2000$ & $16$k & $-51.85377\,[1.7]$ & $-51.85251\,[7.2]$ & $-51.85061\,[3.8]$ & $-77.96681\,[5.4]$ & $-77.96745\,[7.4]$ & $-77.96490\,[11]$ & $-77.96516\,[7.2]$ & $-77.96268\,[5.2]$\\
$3000$ & $24$k & $-51.85383\,[0.40]$ & $-51.85277\,[2.0]$ & $-51.85074\,[1.0]$ & $-77.96708\,[1.5]$ & $-77.96793\,[2.9]$ & $-77.96552\,[4.5]$ & $-77.96569\,[4.3]$ & $-77.96294\,[1.5]$\\
$4000$ & $32$k & $-51.85384\,[0.12]$ & $-51.85282\,[0.74]$ & $-51.85077\,[0.35]$ & $-77.96714\,[0.54]$ & $-77.96806\,[1.4]$ & $-77.96592\,[2.9]$ & $-77.96598\,[2.1]$ & $-77.96299\,[0.53]$\\
\hline
\multicolumn{10}{l}{$U=1.5t$}\\
$2000$ & $16$k & $-47.28628\,[1.7]$ & $-47.28395\,[7.1]$ & $-47.27971\,[4.0]$ & $-71.11114\,[5.3]$ & $-71.11279\,[8.7]$ & $-71.10758\,[12]$ & $-71.10799\,[12]$ & $-71.10231\,[5.3]$\\
$3000$ & $24$k & $-47.28633\,[0.40]$ & $-47.28420\,[2.0]$ & $-47.27984\,[1.0]$ & $-71.11140\,[1.5]$ & $-71.11328\,[3.3]$ & $-71.10866\,[7.0]$ & $-71.10887\,[5.1]$ & $-71.10257\,[1.5]$\\
$4000$ & $32$k & $-47.28634\,[0.13]$ & $-47.28425\,[0.74]$ & $-47.27987\,[0.37]$ & $-71.11146\,[0.54]$ & $-71.11342\,[1.5]$ & $-71.10897\,[2.8]$ & $-71.10908\,[2.2]$ & $-71.10263\,[0.56]$\\
\hline
\multicolumn{10}{l}{$U=2t$}\\
$2000$ & $16$k & $-43.06474\,[1.7]$ & $-43.06112\,[7.0]$ & $-43.05393\,[4.0]$ & $-64.77246\,[5.1]$ & $-64.77535\,[9.2]$ & $-64.76716\,[19]$ & $-64.76782\,[15]$ & $-64.75770\,[5.4]$\\
$3000$ & $23$k & $-43.06480\,[0.40]$ & $-43.06135\,[2.0]$ & $-43.05406\,[1.1]$ & $-64.77271\,[1.4]$ & $-64.77586\,[3.4]$ & $-64.76838\,[6.7]$ & $-64.76863\,[5.1]$ & $-64.75796\,[1.6]$\\
$4000$ & $32$k & $-43.06481\,[0.13]$ & $-43.06140\,[0.73]$ & $-43.05409\,[0.39]$ & $-64.77277\,[0.53]$ & $-64.77601\,[1.5]$ & $-64.76865\,[2.7]$ & $-64.76884\,[2.2]$ & $-64.75802\,[0.58]$\\
\hline
\multicolumn{10}{l}{$U=2.5t$}\\
$2000$ & $16$k & $-39.19660\,[1.6]$ & $-39.19154\,[6.7]$ & $-39.18100\,[4.1]$ & $-58.96196\,[4.9]$ & $-58.96624\,[9.4]$ & $-58.95496\,[20]$ & $-58.95559\,[15]$ & $-58.94047\,[5.4]$\\
$3000$ & $23$k & $-39.19665\,[0.38]$ & $-39.19177\,[1.9]$ & $-39.18114\,[1.1]$ & $-58.96219\,[1.3]$ & $-58.96675\,[3.3]$ & $-58.95600\,[6.4]$ & $-58.95636\,[5.0]$ & $-58.94073\,[1.6]$\\
$4000$ & $32$k & $-39.19666\,[0.12]$ & $-39.19182\,[0.70]$ & $-39.18116\,[0.40]$ & $-58.96225\,[0.50]$ & $-58.96688\,[1.4]$ & $-58.95625\,[2.6]$ & $-58.95656\,[2.1]$ & $-58.94079\,[0.60]$\\
\hline
\multicolumn{10}{l}{$U=3t$}\\
$2000$ & $16$k & $-35.68794\,[1.5]$ & $-35.68145\,[6.2]$ & $-35.66743\,[3.9]$ & $-53.68906\,[4.4]$ & $-53.69478\,[9.1]$ & $-53.68021\,[18]$ & $-53.68094\,[14]$ & $-53.66061\,[5.3]$\\
$3000$ & $23$k & $-35.68798\,[0.35]$ & $-35.68165\,[1.8]$ & $-35.66756\,[1.1]$ & $-53.68927\,[1.2]$ & $-53.69525\,[3.1]$ & $-53.68111\,[5.8]$ & $-53.68164\,[4.6]$ & $-53.66086\,[1.5]$\\
$4000$ & $32$k & $-35.68799\,[0.11]$ & $-35.68169\,[0.64]$ & $-35.66758\,[0.39]$ & $-53.68931\,[0.45]$ & $-53.69537\,[1.3]$ & $-53.68134\,[2.4]$ & $-53.68182\,[1.9]$ & $-53.66092\,[0.59]$\\
\end{tabular}
\end{ruledtabular}
\end{table*}

\bibliography{strings,refs}

\begin{thebibliography}{31}%
\makeatletter
\providecommand \@ifxundefined [1]{%
 \@ifx{#1\undefined}
}%
\providecommand \@ifnum [1]{%
 \ifnum #1\expandafter \@firstoftwo
 \else \expandafter \@secondoftwo
 \fi
}%
\providecommand \@ifx [1]{%
 \ifx #1\expandafter \@firstoftwo
 \else \expandafter \@secondoftwo
 \fi
}%
\providecommand \natexlab [1]{#1}%
\providecommand \enquote  [1]{``#1''}%
\providecommand \bibnamefont  [1]{#1}%
\providecommand \bibfnamefont [1]{#1}%
\providecommand \citenamefont [1]{#1}%
\providecommand \href@noop [0]{\@secondoftwo}%
\providecommand \href [0]{\begingroup \@sanitize@url \@href}%
\providecommand \@href[1]{\@@startlink{#1}\@@href}%
\providecommand \@@href[1]{\endgroup#1\@@endlink}%
\providecommand \@sanitize@url [0]{\catcode `\\12\catcode `\$12\catcode
  `\&12\catcode `\#12\catcode `\^12\catcode `\_12\catcode `\%12\relax}%
\providecommand \@@startlink[1]{}%
\providecommand \@@endlink[0]{}%
\providecommand \url  [0]{\begingroup\@sanitize@url \@url }%
\providecommand \@url [1]{\endgroup\@href {#1}{\urlprefix }}%
\providecommand \urlprefix  [0]{URL }%
\providecommand \Eprint [0]{\href }%
\providecommand \doibase [0]{https://doi.org/}%
\providecommand \selectlanguage [0]{\@gobble}%
\providecommand \bibinfo  [0]{\@secondoftwo}%
\providecommand \bibfield  [0]{\@secondoftwo}%
\providecommand \translation [1]{[#1]}%
\providecommand \BibitemOpen [0]{}%
\providecommand \bibitemStop [0]{}%
\providecommand \bibitemNoStop [0]{.\EOS\space}%
\providecommand \EOS [0]{\spacefactor3000\relax}%
\providecommand \BibitemShut  [1]{\csname bibitem#1\endcsname}%
\let\auto@bib@innerbib\@empty
\bibitem [{\citenamefont {Clar}\ and\ \citenamefont
  {Stewart}(1953)}]{Clar1953}%
  \BibitemOpen
  \bibfield  {author} {\bibinfo {author} {\bibfnamefont {E.}~\bibnamefont
  {Clar}}\ and\ \bibinfo {author} {\bibfnamefont {D.~G.}\ \bibnamefont
  {Stewart}},\ }\bibfield  {title} {\bibinfo {title} {Aromatic hydrocarbons.
  {LXV}. {Triangulene} derivatives},\ }\href
  {https://doi.org/10.1021/ja01107a035} {\bibfield  {journal} {\bibinfo
  {journal} {Journal of the American Chemical Society}\ }\textbf {\bibinfo
  {volume} {75}},\ \bibinfo {pages} {2667–2672} (\bibinfo {year}
  {1953})}\BibitemShut {NoStop}%
\bibitem [{\citenamefont {Pavliček}\ \emph {et~al.}(2017)\citenamefont
  {Pavliček}, \citenamefont {Mistry}, \citenamefont {Majzik}, \citenamefont
  {Moll}, \citenamefont {Meyer}, \citenamefont {Fox},\ and\ \citenamefont
  {Gross}}]{Pavlicek2017}%
  \BibitemOpen
  \bibfield  {author} {\bibinfo {author} {\bibfnamefont {N.}~\bibnamefont
  {Pavliček}}, \bibinfo {author} {\bibfnamefont {A.}~\bibnamefont {Mistry}},
  \bibinfo {author} {\bibfnamefont {Z.}~\bibnamefont {Majzik}}, \bibinfo
  {author} {\bibfnamefont {N.}~\bibnamefont {Moll}}, \bibinfo {author}
  {\bibfnamefont {G.}~\bibnamefont {Meyer}}, \bibinfo {author} {\bibfnamefont
  {D.~J.}\ \bibnamefont {Fox}},\ and\ \bibinfo {author} {\bibfnamefont
  {L.}~\bibnamefont {Gross}},\ }\bibfield  {title} {\bibinfo {title} {Synthesis
  and characterization of triangulene},\ }\href
  {https://doi.org/10.1038/nnano.2016.305} {\bibfield  {journal} {\bibinfo
  {journal} {Nature Nanotechnology}\ }\textbf {\bibinfo {volume} {12}},\
  \bibinfo {pages} {308–311} (\bibinfo {year} {2017})}\BibitemShut {NoStop}%
\bibitem [{\citenamefont {Longuet-Higgins}(1950)}]{LonguetHiggins1950}%
  \BibitemOpen
  \bibfield  {author} {\bibinfo {author} {\bibfnamefont {H.~C.}\ \bibnamefont
  {Longuet-Higgins}},\ }\bibfield  {title} {\bibinfo {title} {Some studies in
  molecular orbital theory {I}. {Resonance} structures and molecular orbitals
  in unsaturated hydrocarbons},\ }\href {https://doi.org/10.1063/1.1747618}
  {\bibfield  {journal} {\bibinfo  {journal} {The Journal of Chemical Physics}\
  }\textbf {\bibinfo {volume} {18}},\ \bibinfo {pages} {265–274} (\bibinfo
  {year} {1950})}\BibitemShut {NoStop}%
\bibitem [{\citenamefont {Sutherland}(1986)}]{Sutherland1986}%
  \BibitemOpen
  \bibfield  {author} {\bibinfo {author} {\bibfnamefont {B.}~\bibnamefont
  {Sutherland}},\ }\bibfield  {title} {\bibinfo {title} {Localization of
  electronic wave functions due to local topology},\ }\href
  {https://doi.org/10.1103/physrevb.34.5208} {\bibfield  {journal} {\bibinfo
  {journal} {Physical Review B}\ }\textbf {\bibinfo {volume} {34}},\ \bibinfo
  {pages} {5208–5211} (\bibinfo {year} {1986})}\BibitemShut {NoStop}%
\bibitem [{\citenamefont {Ovchinnikov}(1978)}]{Ovchinnikov1978}%
  \BibitemOpen
  \bibfield  {author} {\bibinfo {author} {\bibfnamefont {A.~A.}\ \bibnamefont
  {Ovchinnikov}},\ }\bibfield  {title} {\bibinfo {title} {Multiplicity of the
  ground state of large alternant organic molecules with conjugated bonds:
  ({Do} organic ferromagnetics exist?)},\ }\href
  {https://doi.org/10.1007/bf00549259} {\bibfield  {journal} {\bibinfo
  {journal} {Theoretica Chimica Acta}\ }\textbf {\bibinfo {volume} {47}},\
  \bibinfo {pages} {297–304} (\bibinfo {year} {1978})}\BibitemShut {NoStop}%
\bibitem [{\citenamefont {Lieb}(1989)}]{Lieb1989}%
  \BibitemOpen
  \bibfield  {author} {\bibinfo {author} {\bibfnamefont {E.~H.}\ \bibnamefont
  {Lieb}},\ }\bibfield  {title} {\bibinfo {title} {Two theorems on the
  {Hubbard} model},\ }\href {https://doi.org/10.1103/physrevlett.62.1201}
  {\bibfield  {journal} {\bibinfo  {journal} {Physical Review Letters}\
  }\textbf {\bibinfo {volume} {62}},\ \bibinfo {pages} {1201–1204} (\bibinfo
  {year} {1989})}\BibitemShut {NoStop}%
\bibitem [{\citenamefont {Fernández-Rossier}\ and\ \citenamefont
  {Palacios}(2007)}]{FernandezRossier2007}%
  \BibitemOpen
  \bibfield  {author} {\bibinfo {author} {\bibfnamefont {J.}~\bibnamefont
  {Fernández-Rossier}}\ and\ \bibinfo {author} {\bibfnamefont {J.~J.}\
  \bibnamefont {Palacios}},\ }\bibfield  {title} {\bibinfo {title} {Magnetism
  in graphene nanoislands},\ }\href
  {https://doi.org/10.1103/physrevlett.99.177204} {\bibfield  {journal}
  {\bibinfo  {journal} {Physical Review Letters}\ }\textbf {\bibinfo {volume}
  {99}},\ \bibinfo {pages} {177204} (\bibinfo {year} {2007})}\BibitemShut
  {NoStop}%
\bibitem [{\citenamefont {Yazyev}(2010)}]{Yazyev2010}%
  \BibitemOpen
  \bibfield  {author} {\bibinfo {author} {\bibfnamefont {O.~V.}\ \bibnamefont
  {Yazyev}},\ }\bibfield  {title} {\bibinfo {title} {Emergence of magnetism in
  graphene materials and nanostructures},\ }\href
  {https://doi.org/10.1088/0034-4885/73/5/056501} {\bibfield  {journal}
  {\bibinfo  {journal} {Reports on Progress in Physics}\ }\textbf {\bibinfo
  {volume} {73}},\ \bibinfo {pages} {056501} (\bibinfo {year}
  {2010})}\BibitemShut {NoStop}%
\bibitem [{\citenamefont {Mishra}\ \emph {et~al.}(2020)\citenamefont {Mishra},
  \citenamefont {Beyer}, \citenamefont {Eimre}, \citenamefont {Ortiz},
  \citenamefont {Fernández-Rossier}, \citenamefont {Berger}, \citenamefont
  {Gröning}, \citenamefont {Pignedoli}, \citenamefont {Fasel}, \citenamefont
  {Feng},\ and\ \citenamefont {Ruffieux}}]{Mishra2020}%
  \BibitemOpen
  \bibfield  {author} {\bibinfo {author} {\bibfnamefont {S.}~\bibnamefont
  {Mishra}}, \bibinfo {author} {\bibfnamefont {D.}~\bibnamefont {Beyer}},
  \bibinfo {author} {\bibfnamefont {K.}~\bibnamefont {Eimre}}, \bibinfo
  {author} {\bibfnamefont {R.}~\bibnamefont {Ortiz}}, \bibinfo {author}
  {\bibfnamefont {J.}~\bibnamefont {Fernández-Rossier}}, \bibinfo {author}
  {\bibfnamefont {R.}~\bibnamefont {Berger}}, \bibinfo {author} {\bibfnamefont
  {O.}~\bibnamefont {Gröning}}, \bibinfo {author} {\bibfnamefont {C.~A.}\
  \bibnamefont {Pignedoli}}, \bibinfo {author} {\bibfnamefont {R.}~\bibnamefont
  {Fasel}}, \bibinfo {author} {\bibfnamefont {X.}~\bibnamefont {Feng}},\ and\
  \bibinfo {author} {\bibfnamefont {P.}~\bibnamefont {Ruffieux}},\ }\bibfield
  {title} {\bibinfo {title} {Collective all-carbon magnetism in triangulene
  dimers},\ }\href {https://doi.org/10.1002/anie.202002687} {\bibfield
  {journal} {\bibinfo  {journal} {Angewandte Chemie International Edition}\
  }\textbf {\bibinfo {volume} {59}},\ \bibinfo {pages} {12041–12047}
  (\bibinfo {year} {2020})}\BibitemShut {NoStop}%
\bibitem [{\citenamefont {Mishra}\ \emph {et~al.}(2021)\citenamefont {Mishra},
  \citenamefont {Catarina}, \citenamefont {Wu}, \citenamefont {Ortiz},
  \citenamefont {Jacob}, \citenamefont {Eimre}, \citenamefont {Ma},
  \citenamefont {Pignedoli}, \citenamefont {Feng}, \citenamefont {Ruffieux},
  \citenamefont {Fernández-Rossier},\ and\ \citenamefont
  {Fasel}}]{Mishra2021}%
  \BibitemOpen
  \bibfield  {author} {\bibinfo {author} {\bibfnamefont {S.}~\bibnamefont
  {Mishra}}, \bibinfo {author} {\bibfnamefont {G.}~\bibnamefont {Catarina}},
  \bibinfo {author} {\bibfnamefont {F.}~\bibnamefont {Wu}}, \bibinfo {author}
  {\bibfnamefont {R.}~\bibnamefont {Ortiz}}, \bibinfo {author} {\bibfnamefont
  {D.}~\bibnamefont {Jacob}}, \bibinfo {author} {\bibfnamefont
  {K.}~\bibnamefont {Eimre}}, \bibinfo {author} {\bibfnamefont
  {J.}~\bibnamefont {Ma}}, \bibinfo {author} {\bibfnamefont {C.~A.}\
  \bibnamefont {Pignedoli}}, \bibinfo {author} {\bibfnamefont {X.}~\bibnamefont
  {Feng}}, \bibinfo {author} {\bibfnamefont {P.}~\bibnamefont {Ruffieux}},
  \bibinfo {author} {\bibfnamefont {J.}~\bibnamefont {Fernández-Rossier}},\
  and\ \bibinfo {author} {\bibfnamefont {R.}~\bibnamefont {Fasel}},\ }\bibfield
   {title} {\bibinfo {title} {Observation of fractional edge excitations in
  nanographene spin chains},\ }\href
  {https://doi.org/10.1038/s41586-021-03842-3} {\bibfield  {journal} {\bibinfo
  {journal} {Nature}\ }\textbf {\bibinfo {volume} {598}},\ \bibinfo {pages}
  {287–292} (\bibinfo {year} {2021})}\BibitemShut {NoStop}%
\bibitem [{\citenamefont {Hieulle}\ \emph {et~al.}(2021)\citenamefont
  {Hieulle}, \citenamefont {Castro}, \citenamefont {Friedrich}, \citenamefont
  {Vegliante}, \citenamefont {Lara}, \citenamefont {Sanz}, \citenamefont {Rey},
  \citenamefont {Corso}, \citenamefont {Frederiksen}, \citenamefont {Pascual},\
  and\ \citenamefont {Peña}}]{Hieulle2021}%
  \BibitemOpen
  \bibfield  {author} {\bibinfo {author} {\bibfnamefont {J.}~\bibnamefont
  {Hieulle}}, \bibinfo {author} {\bibfnamefont {S.}~\bibnamefont {Castro}},
  \bibinfo {author} {\bibfnamefont {N.}~\bibnamefont {Friedrich}}, \bibinfo
  {author} {\bibfnamefont {A.}~\bibnamefont {Vegliante}}, \bibinfo {author}
  {\bibfnamefont {F.~R.}\ \bibnamefont {Lara}}, \bibinfo {author}
  {\bibfnamefont {S.}~\bibnamefont {Sanz}}, \bibinfo {author} {\bibfnamefont
  {D.}~\bibnamefont {Rey}}, \bibinfo {author} {\bibfnamefont {M.}~\bibnamefont
  {Corso}}, \bibinfo {author} {\bibfnamefont {T.}~\bibnamefont {Frederiksen}},
  \bibinfo {author} {\bibfnamefont {J.~I.}\ \bibnamefont {Pascual}},\ and\
  \bibinfo {author} {\bibfnamefont {D.}~\bibnamefont {Peña}},\ }\bibfield
  {title} {\bibinfo {title} {On-surface synthesis and collective spin
  excitations of a triangulene-based nanostar},\ }\href
  {https://doi.org/10.1002/anie.202108301} {\bibfield  {journal} {\bibinfo
  {journal} {Angewandte Chemie International Edition}\ }\textbf {\bibinfo
  {volume} {60}},\ \bibinfo {pages} {25224–25229} (\bibinfo {year}
  {2021})}\BibitemShut {NoStop}%
\bibitem [{\citenamefont {Cheng}\ \emph {et~al.}(2022)\citenamefont {Cheng},
  \citenamefont {Xue}, \citenamefont {Li}, \citenamefont {Liu}, \citenamefont
  {Xiang}, \citenamefont {Ke}, \citenamefont {Yan}, \citenamefont {Wang},\ and\
  \citenamefont {Yu}}]{Cheng2022}%
  \BibitemOpen
  \bibfield  {author} {\bibinfo {author} {\bibfnamefont {S.}~\bibnamefont
  {Cheng}}, \bibinfo {author} {\bibfnamefont {Z.}~\bibnamefont {Xue}}, \bibinfo
  {author} {\bibfnamefont {C.}~\bibnamefont {Li}}, \bibinfo {author}
  {\bibfnamefont {Y.}~\bibnamefont {Liu}}, \bibinfo {author} {\bibfnamefont
  {L.}~\bibnamefont {Xiang}}, \bibinfo {author} {\bibfnamefont
  {Y.}~\bibnamefont {Ke}}, \bibinfo {author} {\bibfnamefont {K.}~\bibnamefont
  {Yan}}, \bibinfo {author} {\bibfnamefont {S.}~\bibnamefont {Wang}},\ and\
  \bibinfo {author} {\bibfnamefont {P.}~\bibnamefont {Yu}},\ }\bibfield
  {title} {\bibinfo {title} {On-surface synthesis of triangulene trimers via
  dehydration reaction},\ }\href {https://doi.org/10.1038/s41467-022-29371-9}
  {\bibfield  {journal} {\bibinfo  {journal} {Nature Communications}\ }\textbf
  {\bibinfo {volume} {13}},\ \bibinfo {pages} {1705} (\bibinfo {year}
  {2022})}\BibitemShut {NoStop}%
\bibitem [{\citenamefont {Turco}\ \emph {et~al.}(2024)\citenamefont {Turco},
  \citenamefont {Wu}, \citenamefont {Catarina}, \citenamefont {Krane},
  \citenamefont {Ma}, \citenamefont {Fasel}, \citenamefont {Feng},\ and\
  \citenamefont {Ruffieux}}]{Turco2024}%
  \BibitemOpen
  \bibfield  {author} {\bibinfo {author} {\bibfnamefont {E.}~\bibnamefont
  {Turco}}, \bibinfo {author} {\bibfnamefont {F.}~\bibnamefont {Wu}}, \bibinfo
  {author} {\bibfnamefont {G.}~\bibnamefont {Catarina}}, \bibinfo {author}
  {\bibfnamefont {N.}~\bibnamefont {Krane}}, \bibinfo {author} {\bibfnamefont
  {J.}~\bibnamefont {Ma}}, \bibinfo {author} {\bibfnamefont {R.}~\bibnamefont
  {Fasel}}, \bibinfo {author} {\bibfnamefont {X.}~\bibnamefont {Feng}},\ and\
  \bibinfo {author} {\bibfnamefont {P.}~\bibnamefont {Ruffieux}},\ }\bibfield
  {title} {\bibinfo {title} {Magnetic excitations in ferromagnetically coupled
  spin-1 nanographenes},\ }\href {https://doi.org/10.1002/anie.202412353}
  {\bibfield  {journal} {\bibinfo  {journal} {Angewandte Chemie International
  Edition}\ }\textbf {\bibinfo {volume} {63}},\ \bibinfo {pages} {e202412353}
  (\bibinfo {year} {2024})}\BibitemShut {NoStop}%
\bibitem [{\citenamefont {Fern{\'a}ndez-Rossier}(2009)}]{FernandezRossier2009}%
  \BibitemOpen
  \bibfield  {author} {\bibinfo {author} {\bibfnamefont {J.}~\bibnamefont
  {Fern{\'a}ndez-Rossier}},\ }\bibfield  {title} {\bibinfo {title} {Theory of
  single-spin inelastic tunneling spectroscopy},\ }\href
  {https://doi.org/10.1103/PhysRevLett.102.256802} {\bibfield  {journal}
  {\bibinfo  {journal} {Phys. Rev. Lett.}\ }\textbf {\bibinfo {volume} {102}},\
  \bibinfo {pages} {256802} (\bibinfo {year} {2009})}\BibitemShut {NoStop}%
\bibitem [{\citenamefont {Haldane}(1983)}]{Haldane1983}%
  \BibitemOpen
  \bibfield  {author} {\bibinfo {author} {\bibfnamefont {F.~D.~M.}\
  \bibnamefont {Haldane}},\ }\bibfield  {title} {\bibinfo {title} {Nonlinear
  field theory of large-spin {Heisenberg} antiferromagnets: Semiclassically
  quantized solitons of the one-dimensional easy-axis {Néel} state},\ }\href
  {https://doi.org/10.1103/physrevlett.50.1153} {\bibfield  {journal} {\bibinfo
   {journal} {Physical Review Letters}\ }\textbf {\bibinfo {volume} {50}},\
  \bibinfo {pages} {1153–1156} (\bibinfo {year} {1983})}\BibitemShut
  {NoStop}%
\bibitem [{\citenamefont {Affleck}\ \emph {et~al.}(1987)\citenamefont
  {Affleck}, \citenamefont {Kennedy}, \citenamefont {Lieb},\ and\ \citenamefont
  {Tasaki}}]{Affleck1987}%
  \BibitemOpen
  \bibfield  {author} {\bibinfo {author} {\bibfnamefont {I.}~\bibnamefont
  {Affleck}}, \bibinfo {author} {\bibfnamefont {T.}~\bibnamefont {Kennedy}},
  \bibinfo {author} {\bibfnamefont {E.~H.}\ \bibnamefont {Lieb}},\ and\
  \bibinfo {author} {\bibfnamefont {H.}~\bibnamefont {Tasaki}},\ }\bibfield
  {title} {\bibinfo {title} {Rigorous results on valence-bond ground states in
  antiferromagnets},\ }\href {https://doi.org/10.1103/physrevlett.59.799}
  {\bibfield  {journal} {\bibinfo  {journal} {Physical Review Letters}\
  }\textbf {\bibinfo {volume} {59}},\ \bibinfo {pages} {799–802} (\bibinfo
  {year} {1987})}\BibitemShut {NoStop}%
\bibitem [{\citenamefont {Abdelwahab}\ \emph {et~al.}(2025)\citenamefont
  {Abdelwahab}, \citenamefont {Karrasch},\ and\ \citenamefont
  {Rausch}}]{Abdelwahab2025}%
  \BibitemOpen
  \bibfield  {author} {\bibinfo {author} {\bibfnamefont {A.}~\bibnamefont
  {Abdelwahab}}, \bibinfo {author} {\bibfnamefont {C.}~\bibnamefont
  {Karrasch}},\ and\ \bibinfo {author} {\bibfnamefont {R.}~\bibnamefont
  {Rausch}},\ }\bibfield  {title} {\bibinfo {title} {Persistent {Haldane} phase
  in carbon tetris chains},\ }\href
  {https://doi.org/10.1103/physrevb.111.075129} {\bibfield  {journal} {\bibinfo
   {journal} {Physical Review B}\ }\textbf {\bibinfo {volume} {111}},\ \bibinfo
  {pages} {075129} (\bibinfo {year} {2025})}\BibitemShut {NoStop}%
\bibitem [{\citenamefont {Henriques}\ and\ \citenamefont
  {Fernández-Rossier}(2023)}]{Henriques2023}%
  \BibitemOpen
  \bibfield  {author} {\bibinfo {author} {\bibfnamefont {J.~C.~G.}\
  \bibnamefont {Henriques}}\ and\ \bibinfo {author} {\bibfnamefont
  {J.}~\bibnamefont {Fernández-Rossier}},\ }\bibfield  {title} {\bibinfo
  {title} {Anatomy of linear and nonlinear intermolecular exchange in {$S=1$}
  nanographene},\ }\href {https://doi.org/10.1103/physrevb.108.155423}
  {\bibfield  {journal} {\bibinfo  {journal} {Physical Review B}\ }\textbf
  {\bibinfo {volume} {108}},\ \bibinfo {pages} {155423} (\bibinfo {year}
  {2023})}\BibitemShut {NoStop}%
\bibitem [{\citenamefont {Jacob}\ and\ \citenamefont
  {Fernández-Rossier}(2022)}]{Jacob2022}%
  \BibitemOpen
  \bibfield  {author} {\bibinfo {author} {\bibfnamefont {D.}~\bibnamefont
  {Jacob}}\ and\ \bibinfo {author} {\bibfnamefont {J.}~\bibnamefont
  {Fernández-Rossier}},\ }\bibfield  {title} {\bibinfo {title} {Theory of
  intermolecular exchange in coupled spin-$\frac{1}{2}$ nanographenes},\ }\href
  {https://doi.org/10.1103/physrevb.106.205405} {\bibfield  {journal} {\bibinfo
   {journal} {Physical Review B}\ }\textbf {\bibinfo {volume} {106}},\ \bibinfo
  {pages} {205405} (\bibinfo {year} {2022})}\BibitemShut {NoStop}%
\bibitem [{\citenamefont {Saremi}(2007)}]{Saremi2007}%
  \BibitemOpen
  \bibfield  {author} {\bibinfo {author} {\bibfnamefont {S.}~\bibnamefont
  {Saremi}},\ }\bibfield  {title} {\bibinfo {title} {{RKKY} in half-filled
  bipartite lattices: Graphene as an example},\ }\href
  {https://doi.org/10.1103/PhysRevB.76.184430} {\bibfield  {journal} {\bibinfo
  {journal} {Phys. Rev. B}\ }\textbf {\bibinfo {volume} {76}},\ \bibinfo
  {pages} {184430} (\bibinfo {year} {2007})}\BibitemShut {NoStop}%
\bibitem [{\citenamefont {Ruderman}\ and\ \citenamefont
  {Kittel}(1954)}]{Ruderman1954}%
  \BibitemOpen
  \bibfield  {author} {\bibinfo {author} {\bibfnamefont {M.~A.}\ \bibnamefont
  {Ruderman}}\ and\ \bibinfo {author} {\bibfnamefont {C.}~\bibnamefont
  {Kittel}},\ }\bibfield  {title} {\bibinfo {title} {Indirect exchange coupling
  of nuclear magnetic moments by conduction electrons},\ }\href
  {https://doi.org/10.1103/PhysRev.96.99} {\bibfield  {journal} {\bibinfo
  {journal} {Phys. Rev.}\ }\textbf {\bibinfo {volume} {96}},\ \bibinfo {pages}
  {99} (\bibinfo {year} {1954})}\BibitemShut {NoStop}%
\bibitem [{\citenamefont {Kasuya}(1956)}]{Kasuya1956}%
  \BibitemOpen
  \bibfield  {author} {\bibinfo {author} {\bibfnamefont {T.}~\bibnamefont
  {Kasuya}},\ }\bibfield  {title} {\bibinfo {title} {A theory of metallic
  ferro- and antiferromagnetism on {Zener}’s model},\ }\href
  {https://doi.org/10.1143/ptp.16.45} {\bibfield  {journal} {\bibinfo
  {journal} {Progress of Theoretical Physics}\ }\textbf {\bibinfo {volume}
  {16}},\ \bibinfo {pages} {45–57} (\bibinfo {year} {1956})}\BibitemShut
  {NoStop}%
\bibitem [{\citenamefont {Yosida}(1957)}]{Yosida1957}%
  \BibitemOpen
  \bibfield  {author} {\bibinfo {author} {\bibfnamefont {K.}~\bibnamefont
  {Yosida}},\ }\bibfield  {title} {\bibinfo {title} {Magnetic properties of
  {Cu}-{Mn} alloys},\ }\href {https://doi.org/10.1103/PhysRev.106.893}
  {\bibfield  {journal} {\bibinfo  {journal} {Phys. Rev.}\ }\textbf {\bibinfo
  {volume} {106}},\ \bibinfo {pages} {893} (\bibinfo {year}
  {1957})}\BibitemShut {NoStop}%
\bibitem [{\citenamefont {White}(1992)}]{White1992}%
  \BibitemOpen
  \bibfield  {author} {\bibinfo {author} {\bibfnamefont {S.~R.}\ \bibnamefont
  {White}},\ }\bibfield  {title} {\bibinfo {title} {Density matrix formulation
  for quantum renormalization groups},\ }\href
  {https://doi.org/10.1103/physrevlett.69.2863} {\bibfield  {journal} {\bibinfo
   {journal} {Physical Review Letters}\ }\textbf {\bibinfo {volume} {69}},\
  \bibinfo {pages} {2863–2866} (\bibinfo {year} {1992})}\BibitemShut
  {NoStop}%
\bibitem [{\citenamefont {Yang}(1989)}]{Yang1989}%
  \BibitemOpen
  \bibfield  {author} {\bibinfo {author} {\bibfnamefont {C.~N.}\ \bibnamefont
  {Yang}},\ }\bibfield  {title} {\bibinfo {title} {$\eta$ pairing and
  off-diagonal long-range order in a {Hubbard} model},\ }\href
  {https://doi.org/10.1103/physrevlett.63.2144} {\bibfield  {journal} {\bibinfo
   {journal} {Physical Review Letters}\ }\textbf {\bibinfo {volume} {63}},\
  \bibinfo {pages} {2144–2147} (\bibinfo {year} {1989})}\BibitemShut
  {NoStop}%
\bibitem [{\citenamefont {Zhang}(1990)}]{Zhang1990}%
  \BibitemOpen
  \bibfield  {author} {\bibinfo {author} {\bibfnamefont {S.}~\bibnamefont
  {Zhang}},\ }\bibfield  {title} {\bibinfo {title} {Pseudospin symmetry and new
  collective modes of the {Hubbard} model},\ }\href
  {https://doi.org/10.1103/physrevlett.65.120} {\bibfield  {journal} {\bibinfo
  {journal} {Physical Review Letters}\ }\textbf {\bibinfo {volume} {65}},\
  \bibinfo {pages} {120–122} (\bibinfo {year} {1990})}\BibitemShut {NoStop}%
\bibitem [{\citenamefont {McCulloch}\ and\ \citenamefont
  {Gulácsi}(2002)}]{McCulloch2002}%
  \BibitemOpen
  \bibfield  {author} {\bibinfo {author} {\bibfnamefont {I.~P.}\ \bibnamefont
  {McCulloch}}\ and\ \bibinfo {author} {\bibfnamefont {M.}~\bibnamefont
  {Gulácsi}},\ }\bibfield  {title} {\bibinfo {title} {The non-{Abelian}
  density matrix renormalization group algorithm},\ }\href
  {https://doi.org/10.1209/epl/i2002-00393-0} {\bibfield  {journal} {\bibinfo
  {journal} {Europhysics Letters}\ }\textbf {\bibinfo {volume} {57}},\ \bibinfo
  {pages} {852–858} (\bibinfo {year} {2002})}\BibitemShut {NoStop}%
\bibitem [{\citenamefont {Rausch}(2026)}]{Rausch2026}%
  \BibitemOpen
  \bibfield  {author} {\bibinfo {author} {\bibfnamefont {R.}~\bibnamefont
  {Rausch}},\ }\href {https://arxiv.org/abs/2609.25384} {\bibinfo {title}
  {{Lattice} in {Line}: Optimized {DMRG} ordering for complex lattice
  geometries}} (\bibinfo {year} {2026}),\ \Eprint
  {https://arxiv.org/abs/2609.25384} {arXiv:2609.25384 [cond-mat.str-el]}
  \BibitemShut {NoStop}%
\bibitem [{\citenamefont {Hubig}\ \emph {et~al.}(2015)\citenamefont {Hubig},
  \citenamefont {McCulloch}, \citenamefont {Schollw{\"o}ck},\ and\
  \citenamefont {Wolf}}]{Hubig2015}%
  \BibitemOpen
  \bibfield  {author} {\bibinfo {author} {\bibfnamefont {C.}~\bibnamefont
  {Hubig}}, \bibinfo {author} {\bibfnamefont {I.~P.}\ \bibnamefont
  {McCulloch}}, \bibinfo {author} {\bibfnamefont {U.}~\bibnamefont
  {Schollw{\"o}ck}},\ and\ \bibinfo {author} {\bibfnamefont {F.~A.}\
  \bibnamefont {Wolf}},\ }\bibfield  {title} {\bibinfo {title} {Strictly
  single-site {DMRG} algorithm with subspace expansion},\ }\href
  {https://doi.org/10.1103/PhysRevB.91.155115} {\bibfield  {journal} {\bibinfo
  {journal} {Phys. Rev. B}\ }\textbf {\bibinfo {volume} {91}},\ \bibinfo
  {pages} {155115} (\bibinfo {year} {2015})}\BibitemShut {NoStop}%
\bibitem [{\citenamefont {Hubig}\ \emph {et~al.}(2018)\citenamefont {Hubig},
  \citenamefont {Haegeman},\ and\ \citenamefont {Schollwöck}}]{Hubig2018}%
  \BibitemOpen
  \bibfield  {author} {\bibinfo {author} {\bibfnamefont {C.}~\bibnamefont
  {Hubig}}, \bibinfo {author} {\bibfnamefont {J.}~\bibnamefont {Haegeman}},\
  and\ \bibinfo {author} {\bibfnamefont {U.}~\bibnamefont {Schollwöck}},\
  }\bibfield  {title} {\bibinfo {title} {Error estimates for extrapolations
  with matrix-product states},\ }\href
  {https://doi.org/10.1103/physrevb.97.045125} {\bibfield  {journal} {\bibinfo
  {journal} {Physical Review B}\ }\textbf {\bibinfo {volume} {97}},\ \bibinfo
  {pages} {045125} (\bibinfo {year} {2018})}\BibitemShut {NoStop}%
\bibitem [{\citenamefont {Saleem}\ \emph {et~al.}(2024)\citenamefont {Saleem},
  \citenamefont {Steenbock}, \citenamefont {Alhadi}, \citenamefont {Pasek},
  \citenamefont {Bester},\ and\ \citenamefont {Potasz}}]{Saleem2024}%
  \BibitemOpen
  \bibfield  {author} {\bibinfo {author} {\bibfnamefont {Y.}~\bibnamefont
  {Saleem}}, \bibinfo {author} {\bibfnamefont {T.}~\bibnamefont {Steenbock}},
  \bibinfo {author} {\bibfnamefont {E.~R.~J.}\ \bibnamefont {Alhadi}}, \bibinfo
  {author} {\bibfnamefont {W.}~\bibnamefont {Pasek}}, \bibinfo {author}
  {\bibfnamefont {G.}~\bibnamefont {Bester}},\ and\ \bibinfo {author}
  {\bibfnamefont {P.}~\bibnamefont {Potasz}},\ }\bibfield  {title} {\bibinfo
  {title} {Superexchange mechanism in coupled triangulenes forming spin-1
  chains},\ }\href {https://doi.org/10.1021/acs.nanolett.4c01604} {\bibfield
  {journal} {\bibinfo  {journal} {Nano Letters}\ }\textbf {\bibinfo {volume}
  {24}},\ \bibinfo {pages} {7417–7423} (\bibinfo {year} {2024})}\BibitemShut
  {NoStop}%
\end{thebibliography}%

\end{document}